\documentclass[amsmath,amssymb,nofootinbib,notitlepage,superscriptaddress,twocolumn]{revtex4-2}

\usepackage{amsmath,graphicx,mathtools,setspace,subfigure}
\usepackage{amsmath,amssymb,mathtools}
\usepackage[colorlinks=true]{hyperref}

\usepackage{tikz}
\usetikzlibrary{decorations.pathmorphing, intersections, decorations.pathreplacing, calc} 

\usepackage[bb=dsserif]{mathalpha}
\usepackage{bm}

\usepackage[T1]{fontenc} 

\newtagform{brackets}{[}{]}
\usepackage{amsfonts}
\usepackage{color}
\usepackage{graphicx}
\usepackage{amsmath}
\usepackage{amsthm}
\usepackage{mathrsfs}
\usepackage{bm}
\usepackage{comment}
\usepackage{braket}
\usepackage[normalem]{ulem}
\usepackage{upgreek}
\usepackage[export]{adjustbox}

\usepackage{booktabs}

\newcommand{\pd}{\partial}

\usepackage[T1]{fontenc}

\begin{document}

\title{Universality of the Unruh state}

\author{Samuel E. Gralla}
\author{Morifumi Mizuno}
\author{Sepehr Salamat}

\affiliation{Department of Physics, University of Arizona, Tucson, AZ 85721, USA}

\begin{abstract}
It is generally believed that the quantum field state outside of a black hole formed from collapse will settle down to the stationary Unruh state, which contains the steady flux of outgoing thermal radiation first calculated by Hawking.  However, existing arguments for late-time universality focus on the Hawking radiation, without providing the full quantum state.  We adapt a method due to Fredenhagen and Haag (FH) to show that the state indeed approaches the Unruh state in generic gravitational collapse, working for simplicity with a massless Klein-Gordon field in the Schwarzschild spacetime.  The important point is to use the initial-value formulation for correlation functions on an initial surface confined to the exterior region (after black hole formation), so that the collapse portion of the spacetime never appears in the derivation.  Like the FH derivation of Hawking radiation, our derivation of the Unruh state is remarkably general and robust: We assume only that the initial state is regular (Hadamard) on the horizon, Minkowski at infinity, and has decay of correlations at large spacelike separation (cluster decomposition).  While our focus is the full Unruh state, readers interested primarily in the Hawking radiation may still find value in our new derivation, which is inspired by FH but performed and presented differently.  We see no obstacle to extending these results to more complicated settings, such as linearized gravitational fields in the Kerr spacetime.
\end{abstract}

\maketitle

\section{Introduction}
Hawking radiation is one of the most striking predictions of quantum field theory in curved spacetime, pointing to deep connections between gravity and thermodynamics that remain mysterious today \cite{Witten:2024upt}.  Hawking originally worked with a collapsing star and showed that thermal radiation emerges at late times after black hole formation \cite{Hawking:1975vcx}.  Shortly thereafter, Unruh showed that the same results could be achieved by replacing the collapsing star with a boundary condition on the past horizon of the extended Schwarzschild spacetime \cite{Unruh:1976db}.  This defines a particular state on the Schwarzschild exterior---now called the \textit{Unruh state}---that is generally believed to be the universal end result of gravitational collapse.

Given its importance, the evidence for this belief is surprisingly thin.  Although there is a general sense that the Unruh state is the only one with the expected properties, a direct argument of its late-time universality has not yet been given.  Ref.~\cite{Bachelot:1999iw} proves a related statement about smeared correlations, but it is restricted to a particular model of a perfectly reflecting star.  Numerical treatments are similarly restricted to specific spacetimes, presently the collapsing null shell \cite{Juarez-Aubry:2018ofz, Anderson:2019njv,Siahmazgi:2025zys,Siahmazgi:2026oqt}.  An analytical derivation is needed to establish universality, and would also be preferable for the additional physical insight that normally accompanies digestible formulas.

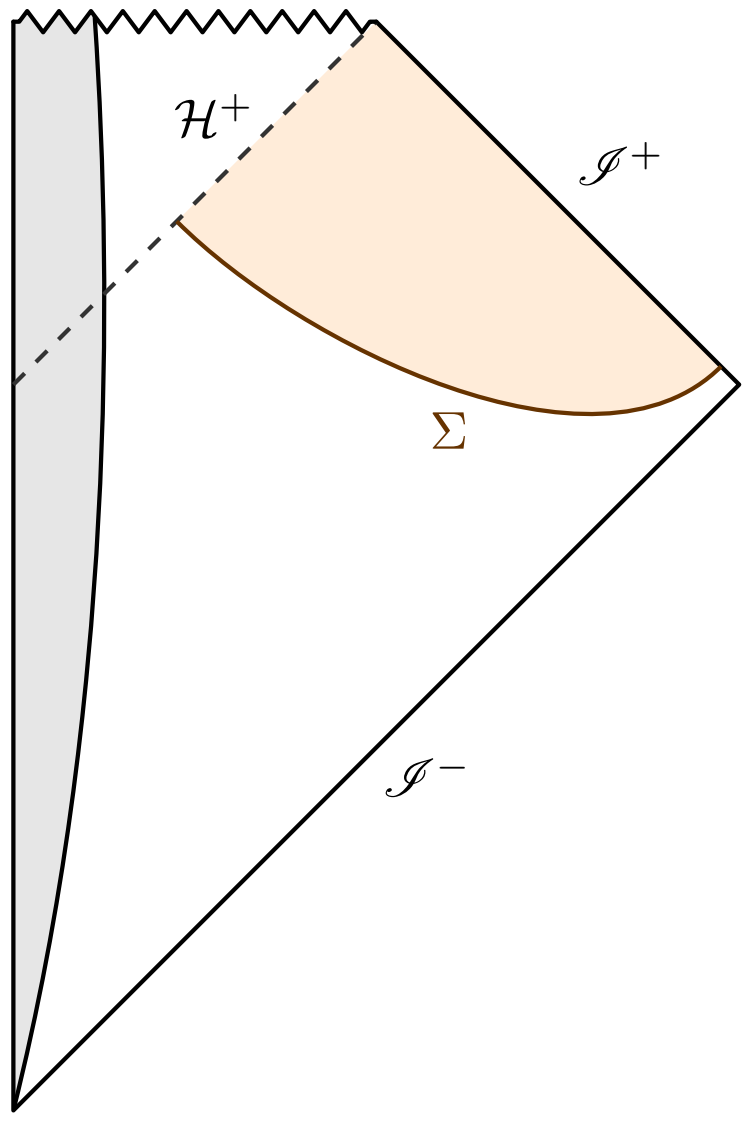
\begin{figure}
    \begin{tikzpicture}[scale=1.2]

  \coordinate (im)    at (0,0);     
  \coordinate (i0)    at (4,4);     
  \coordinate (ip)    at (2,6);     
  \coordinate (topL)  at (0,6);     
  \coordinate (hor0)  at (0,4);     
  \coordinate (surfL) at (0.9,4.9); 
  \coordinate (surfR) at (3.9,4.1); 

  \begin{scope}
    \clip (topL)
      decorate[decoration={zigzag, segment length=6pt, amplitude=2pt,
                           pre length=1.1pt, post length=1.1pt}]
      { -- (ip) }
      -- (i0) -- (im) -- cycle;

    \fill[gray!20]
      (im) .. controls (0.55,2.2) and (0.55,4.5) .. (0.45,6)
      -- (0.44,6.2) -- (0,6.2) -- cycle;

    \draw[thick, black]
      (im) .. controls (0.55,2.2) and (0.55,4.5) .. (0.45,6)
      -- (0.44,6.2);
  \end{scope}

  \fill[orange!15]
    (surfL) to[out=-45, in=-135, looseness=0.8] (surfR)
    -- (ip) -- cycle;

  \draw[thick, line cap=round, line join=round] (topL) -- (im) -- (i0) -- (ip);

  \draw[thick, dashed, black!80] (hor0) -- (ip);
  \node[above left, inner sep=1.5pt, xshift=1pt, yshift=-1pt, black] at (1.35,5.35) {$\mathcal{H}^+$};

  \draw[thick, orange!40!black]
    (surfL) to[out=-45, in=-135, looseness=0.8]
    node[midway, below, yshift=-1pt, orange!40!black] {$\Sigma$} (surfR);

  \draw[thick, black, line cap=round, line join=round, decorate,
    decoration={zigzag, segment length=6pt, amplitude=2pt,
                pre length=1.1pt, post length=1.1pt}]
    (topL) -- (ip);

  \node[below right, inner sep=1pt, black] at (2,2) {$\mathscr{I}^-$};
  \node[above right, black] at (3,5) {$\mathscr{I}^+$};


\end{tikzpicture}
    \caption{Penrose diagram for a collapsing star (gray) illustrating the initial-data surface $\Sigma$ and its future domain of dependence (tan).  We assume that the state is Hadamard where the surface intersects the horizon $\mathcal{H}^+$ (at an arbitrary location outside the matter) and Minkowski where it intersects future null infinity (in the distant past, sometimes denoted $\mathscr{I}^+_-$).  We work exclusively in the tan region; the collapse portion serves only to provide this initial data.}\label{fig:diagram}
\end{figure}

The purpose of this paper is to present such a derivation.  We are inspired by the work of Fredenhagen and Haag (FH) on the Hawking effect \cite{Fredenhagen1990}.  Their key idea was to use the initial-value formulation of the two-point function in a region of the Schwarzschild exterior occurring after collapse (see Fig.~\ref{fig:diagram} for our version of this region).  With extremely minimal assumptions about the two-point function on the initial-value surface, they were able to show that a distant observer indeed sees Hawking radiation at late times.  In addition to providing an elegant, general derivation of the Hawking effect, their approach revealed that the universal nature of the Hawking radiation far away is a direct consequence of the universal (Hadamard) form of the two-point function near the event horizon.  

This is a remarkable achievement, but it is incomplete, since it refers only to the experience of a distant observer.  Furthermore, the paper is written in a somewhat mathematical language that may be unfamiliar to some readers.  In finding a version of the FH approach that recovers the full quantum state (all $n$-point functions everywhere in the exterior at late times), we have formulated the problem in a substantially different manner that provides complementary insight.  We pay particular attention to the way in which the universal Hadamard property near the horizon accounts for the universality of the end state, a relationship that seems to be fundamental in understanding the origin of the Hawking radiation.    

The Unruh state is conventionally defined by a rather unusual boundary condition at the past horizon of the extended spacetime. It would be preferable to define it in a more natural way, without referring to a non-existent past horizon.  On physical grounds, it seems that the Unruh state should be the unique stationary state that is regular on the (future) horizon and contains no incoming particles from infinity.  It is not obvious a priori how to make the latter condition precise, but a uniqueness theorem of this sort does emerge as a corollary of our result, as we discuss at the end of the paper.

Our work shows that the Unruh state is the universal end state of collapse, as expected.  However, it is limited in two important ways.  First, our level of mathematical rigor is lower than desirable for such a fundamentally important problem.  We are generally cavalier about smearing, and do not perform every estimate in detail when arguing that certain contributions vanish at late times.  Second, we restrict to a massless KG field propagating in a spherically symmetric spacetime.  Here the outlook is quite good for any setting with sufficient analytic control.  In particular, it should be possible to extend these results to linearized gravitational perturbations of the Kerr spacetime using the Teukolsky quantization method \cite{IulianoZahn2023}.

The rest of the paper is organized as follows. In Sec.~\ref{sec:setup}, we describe the general approach and list our assumptions on the initial quantum state.  In Sec.~\ref{sec: propagation} we review the initial-value formulation of the $n$-point functions in terms of the causal propagator (retarded minus advanced Green function).  In Sec.~\ref{sec:late-time} we derive the late-time behavior of the propagator in three different limits, and in Sec.~\ref{sec:surface} we select our initial data surface to have three corresponding patches.  In Sec.~\ref{sec:lateUnruh} we derive the late-time behavior of the $n$-point functions, showing that they agree with the Unruh state.  In Sec.~\ref{sec:stationary} we discuss the properties of the Unruh state and compare with other stationary states. Our metric has signature $(-,+,+,+)$ and we set $G=c=\hbar=1$.

\section{Physical setup and assumptions}\label{sec:setup}

Our calculation takes place entirely in the Schwarzschild exterior region, to the future of a surface $\Sigma$ illustrated in Fig.~\ref{fig:diagram}.  The spacetime metric is thus
\begin{equation}
\label{eq: Schwarzschild metric}
    ds^2=-\left(1-\frac{r_H}{r}\right)dt^2+\left(1-\frac{r_H}{r}\right)^{-1}dr^2+r^2d\Omega^2,
\end{equation}
with $r_{H}=2M$ and $d\Omega^2=d\theta^2+\sin^2\theta\,d\varphi^2$.  We will also use the retarded and advanced times 
\begin{align}
    \label{eq: define u v}
    u=t-r^*,\quad  v=t+r^*,
\end{align}
where $r^*=r+r_H\log(r/r_H-1)$ is the tortoise coordinate satisfying $dr^*/dr=(1-r_H/r)^{-1}$.  We also consider the Kruskal versions
\begin{equation}
    \label{eq: define Kruskal}
    U=-e^{-\kappa u}, \quad V=e^{\kappa v},
\end{equation}
where $\kappa=1/(4M)$ is the surface gravity.  The future horizon $\mathcal{H}^+$ is described by $U=0$, and we require only the future portion $V>0$ (finite $v$). 

We consider a massless, minimally coupled scalar field,
\begin{equation}
\label{eq:massless-KG-eq}
\nabla_{a}\nabla^{a}\widehat \phi =0,
\end{equation}
where $\nabla_{a}$ is the spacetime covariant derivative.  The Wightman $n$-point functions in some state are denoted
\begin{equation}
\label{eq:define-Wightman}
W_{n}(x_{1},\cdots,x_{n})=\braket{\widehat\phi(x_{1})\cdots\widehat\phi(x_{n})}.
\end{equation}
We focus exclusively on the $n$-point functions $W_n$, with no direct reference to the field.  In the conventional Hilbert space approach, Eq.~\eqref{eq:define-Wightman} defines $W_n$ for a given state, while in the algebraic approach the $n$-point functions \textit{are} the state and Eq.~\eqref{eq:define-Wightman} is only a suggestive interpretation.  Our work contains only minimal assumptions that fully apply in either formulation.

The important point is that the $n$-point functions satisfy the Klein--Gordon equation for each entry $x_{i}$ ($i=1,\cdots, n$).  Beyond this essential feature, our assumptions are entirely about the behavior of the state on the initial surface $\Sigma$.  In particular, we assume

\textit{(i) The initial state is regular on the horizon.}  We assume the Hadamard form \eqref{eq:scalar_hadamard_parametrix}, which expresses the locally Minkowski nature of field correlations and guarantees finiteness of physical observables such as the expectation value of the stress-energy tensor.

\textit{(ii) The initial state is Minkowski at infinity.}  We assume that the $n$-point functions approach those of the Minkowski vacuum sufficiently rapidly at large $r$ on the initial surface.

\textit{(iii) The initial state has rapid decay of spacelike correlations.}  More precisely, we assume that the truncated $n$-point functions vanish sufficiently rapidly when any two arguments have large spacelike separation, which is a version of the cluster decomposition principle.

These minimal assumptions are easily satisfied in a collapse spacetime that begins from the natural vacuum state.  One simply chooses the Cauchy surface as illustrated in Fig.~\ref{fig:diagram}: it should intersect the horizon outside the collapsing matter, and it should intersect future null infinity sufficiently far in the past.\footnote{In asymptotic analysis, a distinction is sometimes made between the past limit of future null infinity ($\mathscr{I}^{+}_-$), true spatial infinity ($i^0$), and the future limit of past null infinity ($\mathscr{I}^{-}_+$).  Our assumptions could be formulated at any of these points; we choose $\mathscr{I}^{+}_-$ for convenience.}  It is notable that we do \textit{not} assume the quasi-free property initially; this feature emerges at late times as the state approaches the Unruh state.

\section{Initial Value Formulation}\label{sec: propagation}

To express $W_{n}(x_{1},\cdots, x_{n})$ in terms of data on an earlier surface, we use ``Kirchhoff's formula'' (e.g., \cite{Casals:2012px,Poisson:2011nh,Berra-Montiel:2014qua}).  Given an achronal surface $\Sigma$ with future-directed unit\footnote{Null portions of the surface can be handled by a limit or an alternative presentation.} normal \(n^{a}\) and induced volume element \(d\Sigma\), a solution $F$ of the massless KG equation is determined in the (interior of the) future domain of dependence by its initial data via
\begin{equation}
\label{eq:Kirchhoffs-formula}
F(x)=\int_{\Sigma}
\left[F(y)\nabla_{n_y}E(x,y)-E(x,y)\nabla_{n_y}F(y)
\right]d\Sigma_y,
\end{equation}
where \(\nabla_{n_{y}}=n^a\nabla_a\) acts on the \(y\)-argument.  The biscalar $E(x,y)$ may be chosen to be the retarded Green function, but in the quantum field theory context\footnote{$E(x,y)$ arises naturally as the spacetime field commutator $[\widehat{\phi}(x),\widehat{\phi}(y)]=i E(x,y)$ and is frequently called the  ``commutator function'' or ``causal propagator'' \cite{Hack:2018nvh}.} is more natural to use the retarded minus advanced Green function, 
\begin{equation}
\label{eq:define-E(x,y)}
    E(x,y)=G_{\mathrm{ret}}(x,y)-G_{\mathrm{adv}}(x,y),
\end{equation}
which agrees in the relevant region since $G_{\mathrm{adv}}=0$ there.   The retarded/advanced Green functions are defined as the solutions to 
\begin{align}
    \label{eq: define G ret adv}
    \nabla_{a}\nabla^{a}G_{\mathrm{ret/adv}}(x,y)=\delta_{g}(x,y)
\end{align}
which vanish when $x$ is in the past/future of $y$.  Here the derivative acts on the $x$ argument and the delta function $\delta_{g}(x,y)$ satisfies 
\begin{align}
    \int f(x)\delta_{g}(x,y)\sqrt{-g}d^{4}x=f(y).
\end{align}
for any function $f(x)$. 
Since $G_{\rm ret}(x,y)=G_{\rm adv}(y,x)$, $E(x,y)$ is antisymmetric: 
\begin{align}
\label{eq:E(x,y)-antisymmetric}
    E(x,y)=-E(y,x).
\end{align}
Importantly, $E(x,y)$ satisfies the KG equation for both entries because when the operator $\nabla^{a}\nabla_{a}$ acts on Eq.~\eqref{eq:define-E(x,y)}, the right-hand side gives two delta functions that exactly cancel. 
It follows that the integral \eqref{eq:Kirchhoffs-formula} is surface-independent for a given solution $F(x)$ of the KG equation \cite{Wald:1984rg}. 

Since the $n$-point functions $W_n$ obey the KG equation in every argument, they can be expressed in terms of their initial data.  The one-point function is written 
\begin{align}
\label{eq:Kirchhoff one point functioon}
&W_{1}(x)=\int_{\Sigma}d\Sigma_y\,
\left[\nabla_{n_y}E(x,y)-E(x,y)\nabla_{n_y}\right]W_{1}(y),
\end{align}
while the two-point function becomes
\begin{align}
&W_{2}(x,x')\notag
\\
&=\int_{\Sigma}d\Sigma_y\int_{\Sigma}d\Sigma_{y'}\,
\left[\nabla_{n_y}E(x,y)-E(x,y)\nabla_{n_y}\right]
\nonumber \\
&\times
\left[\nabla_{n_{y'}}E(x',y')-E(x',y')\nabla_{n_{y'}}\right]
W_{2}(y,y') .
\label{eq:kirchhoff-W-expanded}
\end{align}
Here we have taken the two surfaces to be the same, but in general they need not be.  The higher-order correlation functions can be similarly expressed as multiple surface integrals. To simplify the notation, let us denote
\begin{align}
    \label{eq: shortened integral}
    &\int_{\Sigma} E_{x,y}\overleftrightarrow{\nabla}_{y} F(y)\notag
    \\
    &\equiv\int_{\Sigma}
\left[F(y)\nabla_{n}E(x,y)-E(x,y)\nabla_{n}F(y)
\right]d\Sigma_y.
\end{align}
Then, the $n$-point function $W_{n}(x_{1},\cdots, x_{n})$ may be written similarly:
\begin{align}
    \label{eq: n point function Kirchhoff}
    &W_{n}(x_{1},\cdots, x_{n})\notag
\\
&=\left(\prod_{i=1}^{n}\int_{\Sigma} E_{x_{i},y_{i}}\overleftrightarrow{\nabla}_{y_{i}} \right)  W_{n}(y_{1},\cdots, y_{n}),
\end{align}
where the index $i$ indicates that the integral and derivative act on the $i$-th argument of $W_{n}(y_{1},\cdots, y_{n})$. 

\section{Late-time behavior of the propagator}\label{sec:late-time}

The Kirchhoff representation makes clear that the late-time behavior of $n$-point functions is determined by the causal propagator $E(x,y)$ in the limit where one point tends to late times.  In order to determine this behavior, it is helpful to represent $E(x,y)$ in terms of a mode expansion (see Appendix~\ref{sec: mode decomposition} for details).  A particularly useful choice of mode functions is the set of scattering modes $f^{\Lambda}_{\omega\ell m}(y)$ \cite{Candelas1980} defined by 
\begin{equation}
    \label{eq: Edington Finkelstein mode}
f^{\Lambda}_{\omega\ell m}(x)
=
\frac{1}{\sqrt{4\pi\omega}}\,
\frac{1}{r}Y_{\ell m}(\theta,\varphi)\,
 e^{-i\omega t}\Psi^{\Lambda}_{\omega\ell}(r),
\end{equation}
with $\Lambda\in\{\mathrm{in},\mathrm{up}\}$ and $\omega>0$, and $Y_{\ell m}(\Omega)$ are the spherical harmonics.
The radial functions $\Psi^{\Lambda}_{\omega\ell}(r)$ satisfy
\begin{equation}
\left(
\frac{d^{2}}{d r_*^{2}}
+
\omega^{2}
-
V_{\ell}(r)
\right)
\Psi^{\Lambda}_{\omega\ell}(r)=0.
\end{equation}
where the potential $V_{\ell}(r)$ is given by
\begin{equation}
V_{\ell}(r)
=
\Bigl(1-\frac{r_{H}}{r}\Bigr)
\Bigl(
\frac{\ell(\ell+1)}{r^{2}}
+
\frac{r_{H}}{r^{3}}
\Bigr).
\end{equation}
The radial functions $\Psi^{\Lambda}_{\omega\ell}(r)$ are chosen so that
\begin{equation}
\label{eq: Psi in}
\Psi^{\mathrm{in}}_{\omega\ell}(r)
\sim
\begin{cases}
\tau^{\mathrm{in}}_{\omega\ell}e^{-i\omega r^{*}},
& r^{*}\to -\infty,\\[4pt]
e^{-i\omega r^{*}}
+
\rho^{\mathrm{in}}_{\omega\ell}e^{i\omega r^{*}},
& r^{*}\to +\infty,
\end{cases}
\end{equation}
and
\begin{equation}
\label{eq: Psi up}
\Psi^{\mathrm{up}}_{\omega\ell}(r)
\sim
\begin{cases}
e^{i\omega r^{*}}
+
\rho^{\mathrm{up}}_{\omega\ell}e^{-i\omega r^{*}},
& r^{*}\to -\infty,\\[4pt]
\tau^{\mathrm{up}}_{\omega\ell}e^{i\omega r^{*}},
& r^{*}\to +\infty .
\end{cases}
\end{equation}
We call these scattering modes because of their relationship to scattering experiments on the full Schwarzschild exterior.  The ``in'' modes are defined by the condition that no radiation enters the exterior from the white hole region, as needed to characterize a conventional scattering experiment where waves are sent ``in'' from infinity. The ``up'' modes, on the other hand, are geared up for a scattering experiment with waves instead sent ``up'' from the white hole; these modes have no incoming radiation from infinity.

In terms of the scattering modes, the causal propagator $E(x,y)$ may be written using \eqref{eq:E(x,y)-mode} as
\begin{align}
\label{eq:E(x,y)-Eddington-Finkelstein-modes}
E(x,y)=&i\sum_{\ell,m}\int_{0}^{\infty}d\omega\sum_{\Lambda=\mathrm{in},\mathrm{up}}f^{\Lambda}_{\omega\ell m}(y)f^{\Lambda *}_{\omega\ell m}(x)+\text{c.c.}.
\end{align}
where c.c. is the complex conjugate. We emphasize that Eq.~\eqref{eq:E(x,y)-Eddington-Finkelstein-modes} is a purely classical quantity (since $E(x,y)$ is simply defined by Eq.~\eqref{eq:define-E(x,y)}) and has no reference to the quantum state, and the choice of modes~\eqref{eq: Edington Finkelstein mode} is no more significant than computational convenience.

To express the late-time limit of $E(x,y)$ in its first argument, we let $x_0$ be a fixed point in the Schwarzschild exterior,
\begin{align}
    x_0=(t_0,r_0,\Omega_0), \qquad (r_{0}>r_{H})
\end{align}
and write the field point $x$ as
\begin{equation}
    \label{eq: define late time}
    x=(t_0+T,r_0,\Omega_0).
\end{equation}
Using the explicit form of $f^{\Lambda}_{\omega\ell m}$ \eqref{eq: Edington Finkelstein mode} in the expression \eqref{eq:E(x,y)-Eddington-Finkelstein-modes} for $E(x,y)$, we can see that the $T$ dependence of $E(x,y)$ solely comes from the factor $e^{i\omega T}$ as 
\begin{align}
    \label{eq:E(x,x')-T}
    &E(x,y)\notag
    \\
    &=i\sum_{\ell,m}\int_0^\infty d\omega\sum_{\Lambda=\mathrm{in},\mathrm{up}}e^{i\omega T}f^\Lambda_{\omega\ell m}(y)f^{\Lambda *}_{\omega\ell m}(x_0)+\text{c.c.}.
\end{align}

We now consider how Eq.~\eqref{eq:E(x,x')-T} behaves in the limit of $T\to\infty$. 
Since the factor $e^{i\omega T}$ becomes increasingly oscillatory in the late-time limit, we would naively expect that the $\omega$ integral in Eq.~\eqref{eq:E(x,x')-T} is suppressed. Indeed, this is the case for \textit{fixed} $y$ since there is no factor in $f^\Lambda_{\omega\ell m}(y)f^{\Lambda *}_{\omega\ell m}(x_0)$ that compensates the high oscillation coming from $e^{i\omega T}$. Thus we have decay in a distributional sense,
\begin{align}
    \label{eq: E to 0 fixed y}
    \lim_{T\to\infty}E(x,y) = 0 \qquad (\text{fixed } y).
\end{align}

If the source point $y$ is not fixed, but instead varies like some prescribed function $y(T)$, then the propagator need not vanish as $T \to \infty$.  After all, signals can propagate to arbitrarily late times if they originate from arbitrarily distant regions.  Similarly, the famous redshift effect of an event horizon means that signals originating from arbitrarily close to the horizon will arrive at arbitrarily late times.  That is, we expect useful large-$T$ approximations of $E(x,y)$ when $y$ is chosen to approach the horizon or infinity at a suitable rate with $T\to \infty$.

First consider $y$ near the horizon, where we can use near-horizon asymptotic form of the mode functions~\eqref{eq: Psi in} and \eqref{eq: Psi up}.  The dependence on $y$ and $T$ in the general expression \eqref{eq:E(x,x')-T} is of the form $e^{i\omega T}f^{\Lambda}_{\omega\ell m}(y)$ where $\Lambda\in \{\textrm{in},\textrm{up}\}$.  Expanding the up mode near the horizon gives
\begin{align}
\label{eq:f-up-small-r*}
&e^{i\omega T}f^{\mathrm{up}}_{\omega\ell m}(y)\notag
\\
&=e^{i\omega T}\frac{1}{\sqrt{4\pi\omega}}\,
\frac{1}{r}Y_{\ell m}(\Omega)\,
 e^{-i\omega t}\Psi^{\rm up}_{\omega\ell}(r)\notag
 \\
 &\simeq e^{i\omega T}\frac{1}{\sqrt{4\pi\omega}}\,
\frac{1}{r_H}Y_{\ell m}(\Omega)\,
 e^{-i\omega t}\left(e^{i \omega r_*}+\rho^{\rm up}_{\omega\ell}e^{- i \omega r_*}\right)\notag
 \\
 &=\frac{1}{\sqrt{4\pi\omega}}\,
\frac{1}{r_{H}}Y_{\ell m}(\Omega)\,\left(
e^{-i\omega (u-T)}+\rho^{\mathrm{up}}_{\omega\ell}e^{-i\omega (v-T)}\right),
\end{align}
where $t,\Omega=(\theta,\phi), r_*, u, v$ all refer to $y$.  We can use this expression to identify a useful way to take $y$ to the horizon as a function $y(T)$ with $T \to \infty$.  The horizon is described by finite $v$ and infinite $u$.  In particular, we can take $v$ fixed and let $u$ become large with $T$, such that $u-T$ is a constant.  In this case the second term in \eqref{eq:f-up-small-r*} is rapidly oscillating as $T \to \infty$ and will vanish after integration over $\omega$, but the first term will survive.  It is therefore consistent to replace
\begin{align}
\label{eq:f-up-small-r* 2}
   e^{i\omega T}f^{\mathrm{up}}_{\omega\ell m}(y)\to \frac{1}{\sqrt{4\pi\omega}}\,
\frac{1}{r_{H}}Y_{\ell m}(\Omega)\,
e^{-i\omega (u-T)}
\end{align}
in this special limit $T \to \infty$ with $v$ fixed and $y$ approaching the horizon as $u-T=\rm{const}$.  Repeating the calculation for the in mode, we find that there is only an $e^{-i\omega(v-T)}$ term, which vanishes in this limit:
\begin{align}
\label{eq:f-in-small-r* 2}
    e^{i\omega T}f^{\mathrm{in}}_{\omega\ell m}(y)\to 0
\end{align}
Making these replacements in \eqref{eq:E(x,x')-T} gives 
\begin{align}
    \label{eq: E to EH horizon}\lim_{T\to\infty}E(x,y)=\mathcal{E}_{\mathcal{H}^{+}} \quad (\text{fixed } v\ \& \ u-T)
\end{align}
where $\mathcal{E}_{\mathcal{H}^{+}}$ is given by 
\begin{align}
    \label{eq: define Ehorizon}
       \mathcal{E}_{\mathcal H^{+}}
    &=i\sum_{\ell,m}\int_0^\infty d\omega\frac{Y_{\ell m}(\Omega)e^{-i\omega (u-T)}f^{\mathrm{up} *}_{\omega\ell m}(x_0)}{r_{H}\sqrt{4\pi\omega}}+\text{c.c.}\notag
    \\
   &= i\sum_{\ell,m}\int_0^\infty d\omega\frac{Y_{\ell m}(\Omega)e^{-i\omega u}f^{\mathrm{up} *}_{\omega\ell m}(x)}{r_{H}\sqrt{4\pi\omega}}+\text{c.c.}.
\end{align}
Notice that only the ``up'' modes appear; these modes describe propagation ``up'' from the near-horizon region.

The case of $y$ approaching infinity can be handled in a precisely analogous manner, by expanding at large $r$.  In this case it is the in mode that displays two behaviors,
\begin{align}
    \label{eq:f-in-large-r*}
&e^{i\omega T}rf^{\mathrm{in}}_{\omega\ell m}(y)\notag
\\
&\simeq\frac{1}{\sqrt{4\pi \omega}}Y_{\ell m}(\Omega)\left(
e^{-i\omega (v-T)}+\rho^{\mathrm{in}}_{\omega\ell}e^{-i\omega (u-T)}\right).
\end{align}
We let $y$ approach $\mathscr{I}^+$ by taking $u$ fixed, while $v$ grows with $T$ such that $v-T$ is fixed.   The second term is oscillatory and vanishes at large $T$ after integration over $\omega$, while the first term survives, allowing the replacement
\begin{align}
    \label{eq:f-in-large-r* 2}
    e^{i\omega T}rf^{\mathrm{in}}_{\omega\ell m}(y)\to 
    \frac{1}{\sqrt{4\pi \omega}}Y_{\ell m}(\Omega)\
e^{-i\omega (v-T)}.
\end{align}
The up mode, by contrast, contains only the $u-T$ term and vanishes entirely,
\begin{align} 
\label{eq:f-up-large-r* 2}
    e^{i\omega T}rf^{\mathrm{up}}_{\omega\ell m}(y)\to 0.
\end{align}
Making these replacements in Eq.~\eqref{eq:E(x,y)-Eddington-Finkelstein-modes}, we obtain
\begin{align}
    \label{eq: E to Efar infinity}
    \lim_{T\to\infty}r E(x,y)=\mathcal{E}_{\rm far} \qquad (\text{fixed } v-T \ \& \ u)
\end{align}
where 
\begin{align}
    \label{eq: define Einfinity}
    \mathcal{E}_{\rm far}&=i\sum_{\ell,m}\int_0^\infty d\omega \frac{Y_{\ell m}(\Omega)e^{-i\omega (v-T)}f^{\mathrm{in} *}_{\omega\ell m}(x_{0})}{\sqrt{4\pi \omega}}+\text{c.c.},\notag
    \\
    &=i\sum_{\ell,m}\int_0^\infty d\omega \frac{Y_{\ell m}(\Omega)e^{-i\omega v}f^{\mathrm{in} *}_{\omega\ell m}(x)}{\sqrt{4\pi \omega}}+\text{c.c.}.
\end{align}
Notice that only the ``in'' modes appear; these modes describe propagation ``in'' from infinity.

\begin{table}[t]
\centering
\renewcommand{\arraystretch}{1.3}
\setlength{\tabcolsep}{10pt}
\begin{tabular}{@{} c c r@{\;$\to$\;}l @{}}
\toprule
Source region & Fixed & \multicolumn{2}{c}{$T \to \infty$} \\
\midrule
mid & $y$ & $E(x,y)$ & $0$ \\
$\mathcal{H}^+$ & $u-T,\; v$ & $E(x,y)$ & $\mathcal{E}_{\mathcal{H}^+}$ \\
$\mathscr{I}^+$ & $u,\; v-T$ & $rE(x,y)$ & $\mathcal{E}_{\mathrm{far}}$ \\
\bottomrule
\end{tabular}
\caption{
Behavior of the causal propagator $E(x,y)$ at late times in the field point $x$, for different behaviors of the source point $y$. Here $T$ is the Schwarzschild time of a stationary observer $x$ measured relative to an arbitrary reference time, while $u$ and $v$ are the retarded and advanced times of the source point $y$.  Different choices for how $y$ depends on $T$ define different limits.
}
\label{tab:E_late}
\end{table}

Table~\ref{tab:E_late} summarizes the three main large-$T$ limits.  We will also need to consider intermediate limits where $y$ approaches $\mathcal{H}^+$ or $\mathscr{I}^+$ at a rate slower than linear in $T$.  (We will choose $\sqrt{T}$ for definiteness.)  In these cases both $u-T$ and $v-T$ tend to $-\infty$, so both terms $e^{-i\omega(u-T)}$ and $e^{-i\omega(v-T)}$ in the end behaviors are rapidly oscillating and may be dropped.  Thus $E(x,y) \to 0$ in an intermediate horizon limit, and $r E(x,y) \to 0$ in an intermediate infinity limit.

\section{Splitting of Kirchhoff  integrals}\label{sec:surface}

\begin{figure}[t]
\centering
\begin{tikzpicture}[scale=2.4]

    \coordinate (H_start) at (0.4, 4.4);
    \coordinate (ip)      at (2.0, 6.0);
    \coordinate (fni_bot) at (3.6, 4.4);

    \draw[thick, dashed] (H_start) -- (ip) node[midway, above left] {$\mathcal{H}^+$};

    \draw[thick] (fni_bot) -- (ip) node[midway, above right] {$\mathscr{I}^+$};

    \coordinate (P_H)  at (0.95, 4.95);
    \coordinate (P_ab) at (1.28, 4.62);

    \coordinate (P_cd)  at (2.72, 4.62);
    \coordinate (P_FNI) at (3.05, 4.95);

    \draw[semithick, densely dotted, black!70] (P_ab) -- +(-0.12, -0.19)
        node[below=-2.5pt, xshift=-7pt, font=\scriptsize, black] {$u=a_0\sqrt{T}$};

    \draw[semithick, densely dotted, black!70] (P_cd) -- +(0.12, -0.19)
        node[below=-2.5pt, xshift=2pt, font=\scriptsize, black] {$v=c_0\sqrt{T}$};

    \draw[very thick, green!55!black] (P_H) -- (P_ab)
        node[midway, sloped, below=1.5pt, font=\scriptsize, green!55!black] {$v=v_0$}
        node[midway, sloped, above=1.5pt, font=\small, green!45!black] {$N_{\mathcal{H}^+}$};

    \draw[very thick, red] (P_ab) .. controls (1.65, 4.18) and (2.35, 4.18) .. (P_cd);

    \draw[very thick, blue!75!black] (P_cd) -- (P_FNI)
        node[midway, sloped, below=1.5pt, font=\scriptsize, blue!75!black] {$u=u_0$}
        node[midway, sloped, above=1.5pt, font=\small, blue!75!black] {$N_{\rm far}$};

    \filldraw[black] (P_ab) circle (0.55pt);
    \filldraw[black] (P_cd) circle (0.55pt);

    \node[red, font=\small, above=3pt] at (2.00, 4.29) {$\Sigma_{\rm mid}$};

    \coordinate (x) at (2.00, 5.70);
    \filldraw[black] (x) circle (0.72pt) node[below=3pt] {$x(T)$};
    \draw[-latex, thick, shorten <=2pt, shorten >=1.1pt] (x) -- (ip);

    \filldraw[gray] (ip) circle (0.72pt) node[above=3pt, black] {$i^+$};

\end{tikzpicture}
\caption{Our initial data surface $\Sigma$ is precisely null in neighborhoods of $\mathcal{H}_+$ and $\mathscr{I}^+$.  We split the surface into three regions $N_{\mathcal H^+}$, $\Sigma_{\rm mid}$, and $N_{\mathrm{far}}$ as a function of the late-time observation time $T$.  The intermediate $\sqrt{T}$ scaling of the split points confines $N_{\mathcal H^+}$ and $N_{\mathrm{far}}$ to the near-horizon and large-radius regions, respectively, while keeping them wide enough to carry the non-zero contributions from these regions that completely determine the two-point function as $T \to \infty$.}
\label{fig:cauchy-symmetric}
\end{figure}
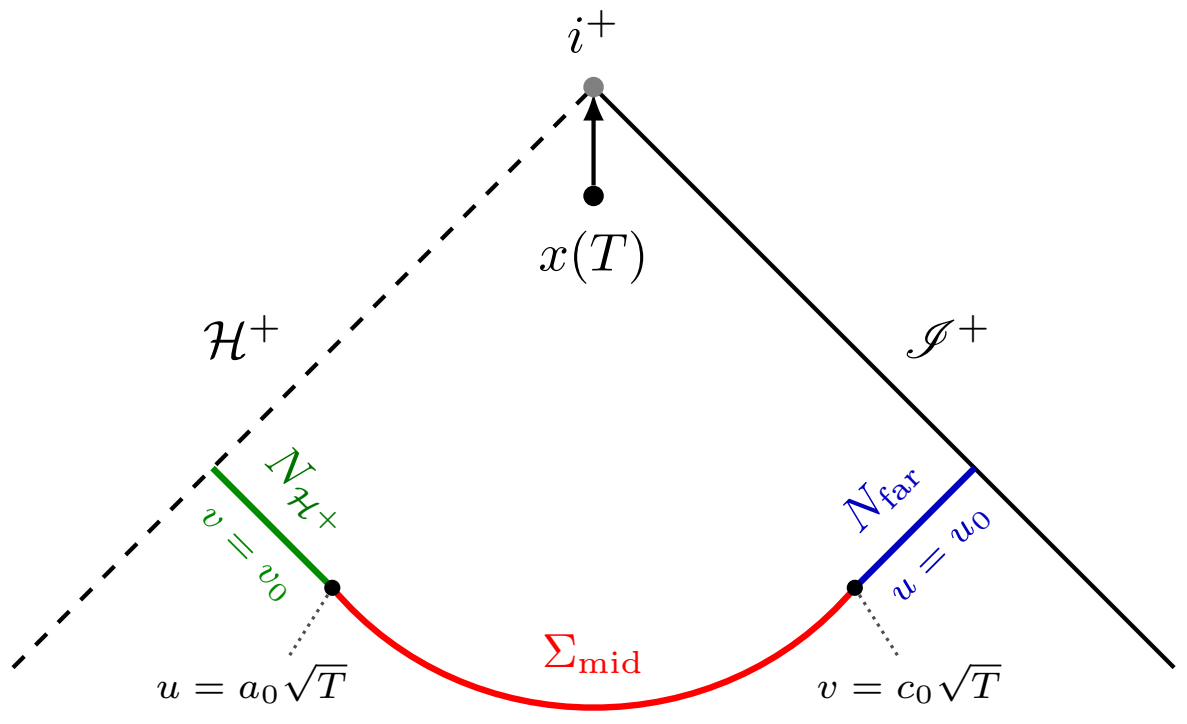

Our general strategy for evaluating Kirchhoff integrals is to split the initial surface into three regions corresponding to the three late-time limits of $E(x,y)$ derived in the previous section.  It is computationally convenient to take the near-horizon and near-infinity pieces to be precisely null, which also matches the way the limits were formulated.  These two null surfaces are joined together by an arbitrary middle region to form an achronal surface.  The joining points are taken to vary with $T$, approaching the end points (horizon/infinity) at an intermediate rate, such that the horizon/infinity approximations are justified over the entire end portions of the surface.  Picking a rate of $\sqrt{T}$ for definiteness, we define 
\begin{align}
    \label{eq: define Nhorizon}
    N_{\mathcal{H}^{+}}&=\left\{(u,v,\Omega) \ | \ a_0\sqrt{T} \leq u <\infty,  v=v_0\right\},
    \\
    \label{eq: define Nfar}
    N_{\rm far}&=\left\{(u,v,\Omega) \ | \ c_0\sqrt{T} \leq v < \infty, u=u_0\right\},
\end{align}
where $a_0,c_0$ are positive constants included for dimensional reasons, while $u_0,v_0$ are constants specifying the surface.  Denoting the arbitrary middle part by $\Sigma_{\rm mid}$, our complete surface is
\begin{align}
    \label{eq: define Sigma(T)}
    \Sigma
    =N_{\mathcal{H}^{+}}(T)\cup \Sigma_{\rm mid}(T)\cup N_{\rm far}(T).
\end{align}
This surface is illustrated in Fig.~\ref{fig:cauchy-symmetric}.

The advantage of using null surfaces is that the Kirchhoff integrand can be simplified using integration by parts.  On $N_{\mathcal{H}^+}$, the volume element and derivative become
\begin{align}
    d\Sigma n^{\mu}\partial_{\mu}\to  r_{H}^{2}d\Omega \,du\partial_{u}
\end{align}
where the derivative $\partial_{u}$ is taken with fixed $v$.  Then the portion of the Kirchhoff integral \eqref{eq:Kirchhoffs-formula} arising from $N_{\mathcal{H}^+}$ becomes
\begin{align}
    \label{eq: horizon integral}
     & F(x)|_{N_\mathcal{H^+}}=\int_{a_{0}\sqrt{T}}^{\infty}r_{H}^2 du \int d\Omega
     \Big[F(y)\partial_{u}E(x,y) \notag\\ & \qquad \qquad \qquad \qquad \qquad \qquad -E(x,y)\partial_u F(y)\Big]\notag
     \\
     &=
     -2\int_{a_{0}\sqrt{T}}^{\infty} r_{H}^2du \int d\Omega \,E(x,y)\partial_u F(y)\notag
     \\
     &\qquad+\int r_{H}^2 d\Omega \left[E(x,y)F(y)\right]_{u=a_{0}\sqrt{T}}^{u=\infty}\notag
     \\
     &=-2\int_{a_{0}\sqrt{T}}^{\infty}r_{H}^2du \int d\Omega \,\mathcal{E}_{\mathcal{H}^{+}}(x,y)\partial_u F(y) 
\end{align}
We used integration by parts to move from the first line to the second, after which we dropped the boundary term.  The two parts of the boundary term vanish for different reasons.  The upper part $u=\infty$ pushes $y$ to the event horizon, where it is out of causal contact with $x$ (this $u\to\infty$ limit occurs before the $T\to\infty$ limit), so $E(x,y)$ vanishes.  On the other hand, the lower endpoint approaches the horizon too slowly and vanishes by the argument given at the end of section \ref{sec:late-time}.\footnote{When we invoke large-$T$ decay of $E(x,y)$ to justify vanishing contributions to a Kirchhoff integral, we implicitly assume suitable properties of the accompanying initial data, here represented by a function $F$.  We do not always specify the needed properties in detail.}  The remaining integral is entirely in the region of validity of the near-horizon approximation \eqref{eq: E to EH horizon} as $T \to \infty$, so we make that replacement in the integrand.

An analogous calculation can be performed for the far region:
\begin{align}
    \label{eq: infinity integral}
     &F(x)|_{N_\mathcal{\rm far}}=\int_{c_{0}\sqrt{T}}^{\infty}dv \int d\Omega \ r^{2}\Big[F(y)\partial_{v}E(x,y) \notag \\ & \qquad \qquad \qquad \qquad \qquad \qquad \quad  -E(x,y)\partial_v F(y)\Big]\notag
     \\
     &=\int_{c_{0}\sqrt{T}}^{\infty}dv \int d\Omega
     \Big[rF(y)\partial_{v}(rE(x,y)) \notag \\ & \qquad \qquad \qquad \qquad -rE(x,y)\partial_v (rF(y))\Big]\notag
     \\
     &=
     -2\int_{c_{0}\sqrt{T}}^{\infty}dv \int d\Omega \, r\,E(x,y)\partial_v (rF(y))\notag
     \\
     &\qquad+\int d\Omega \left[(rE(x,y))(rF(y))\right]_{v=c_{0}\sqrt{T}}^{v=\infty}\notag
     \\
     &=-2\int_{c_{0}\sqrt{T}}^{\infty}dv \int d\Omega \,\mathcal{E}_{\rm far}(x,y)\partial_v (rF(y)) 
\end{align}
Again, the upper part of the boundary term vanishes by spacelike separation between $x$ and $y$ ($v\to\infty$ has $y$ approaching $\mathscr{I}^+$), while the lower part vanishes because it approaches infinity too slowly (assuming $r F$ has a finite limit)---see discussion at the end of Sec.~\ref{sec:late-time}.   The remaining integral is then in the region of applicability of the far limit \eqref{eq: E to Efar infinity}, and that replacement can be used.

Finally, we turn to the mid portion of the integral.  We may take the surface $\Sigma_{\rm mid}(T)$ to have a fixed spacelike region together with null ends that grow towards $\mathcal{H}_+$ and $\mathscr{I}^+$ at intermediate rates.  As $T \to \infty$, the fixed region requires the fixed-$y$ behavior of $E(x,y)$, while the null ends require the behavior of $E(x,y)$ and $r E(x,y)$ at intermediate rates near $\mathcal{H}_+$ and $\mathscr{I}^+$.  In both cases $E(x,y)$ tends to zero, and hence the integral vanishes (again assuming suitable properties of the initial data).\footnote{For example, typical radiative behavior $\pd_v(rF)\sim1/r^2$ would guarantee vanishing of the middle contribution near $\mathscr{I}^+$.}  In practice, this means that integrals over $\Sigma(T)$ in $n$-point function formulas may be replaced by integrals over just the edge portions.  To simplify the notation, let us introduce
\begin{align}
    \int \mathcal{E}_{\mathcal{H}^+}\partial_{u}&\equiv \int_{a_{0}\sqrt{T}}^{\infty}r_{H}^{2}du \int d\Omega \mathcal{E}_{\mathcal{H}^+}(x,y)\partial_{u},
    \\
     \int \mathcal{E}_{\rm far}\partial_{v}&\equiv \int_{c_{0}\sqrt{T}}^{\infty}dv\int d\Omega    \mathcal{E}_{\rm far}(x,y)\partial_{v}r,
\end{align}
where it is understood that the derivatives act on everything to their right.  Then we have the following substitution at large $T$,
\begin{align}
    \label{eq: null integral}
    \int_{\Sigma} E_{x,y}\overleftrightarrow{\nabla}_{y} \to  -2\left(\int \mathcal{E}_{\mathcal{H}^+}\,\partial_{u}+ \int  \mathcal{E}_{\rm far}\,\partial_{v}\right). 
\end{align}
The $n$-point functions \eqref{eq: n point function Kirchhoff} may thus be written
\begin{align}
    \label{eq: n point W}
   &W_{n}(x_{1},\cdots x_{n})=(-2)^{n}\times\notag
   \\
   &
   \prod_{i=1}^{n}
   \left(\int \mathcal{E}_{\mathcal{H}^+}^{i}\,\partial_{u_i}+ \int  \mathcal{E}_{\rm far}^{i}\,\partial_{v_i}\right) W_{n}(y_{1},\cdots y_{n}),
\end{align}
where the index $i$ denotes that the operation acts on the $i$-th argument of $ W_{n}(y_{1},\cdots y_{n})$. 

\section{Emergence of the Unruh state at late times}\label{sec:lateUnruh}

We have now assembled the ingredients needed to derive the late-time quantum state.  After a warm-up showing that the one-point function vanishes, we derive the late-time behavior of the two-point function and show that it matches the Unruh state.  We then show that all the $n$-point functions agree with those of the Unruh state (which is a quasifree state) by demonstrating that the truncated $n$-point functions ($n\geq3$) vanish at late times.

\subsection{One-point function}

We begin with the one-point function.  We will find that it vanishes at late times, which is essentially equivalent to decay of classical solutions.  We give an independent argument for this well-established property mainly as a warm-up and point of comparison for the late-time behavior of the two-point function, which does not vanish.

Taking $n=1$ in Eq.~\eqref{eq: n point W}, the one-point function $W_{1}(x)$ is written as
\begin{align}
     \label{eq: one point function}
   & W_1(x)=W_{1,\mathcal{H}^+}(x)+ W_{1,\rm far}(x),
\end{align}
with
\begin{align}
    \label{eq: W1 from horizon}
    &W_{1,\mathcal{H}^+}(x)\notag
    \\
    &=-2\int_{a_{0}\sqrt{T}}^{\infty}du r_H^2\int d\Omega\mathcal{E}_{\mathcal{H}^+}(x,y)\,
    \partial_{u}W_{1}(y),
    \\
    \label{eq: W1 from infinity}
    &W_{1,\rm far}(x)\notag
    \\
    &=-2\int_{c_{0}\sqrt{T}}^{\infty}dv  \int d\Omega \mathcal{E}_{\rm far}(x,y)\,
    \partial_{v}(rW_{1}(y)). 
\end{align}
To show that the horizon contribution~\eqref{eq: W1 from horizon} vanishes, we first write $\partial_{u}W_1(y_{1})$ using the regular Kruskal coordinate $U$ (defined in Eq.~\eqref{eq: define Kruskal}) as
\begin{align}
    \partial_{u}W_1(y)=\kappa e^{-\kappa u}\partial_{U}W_1(y).
\end{align}
Since $U$ is a regular coordinate, $\partial_{U}W_1(y)$ is regular on the horizon. Since the integral range is concentrated near the horizon as $T\to \infty$, we can replace $\partial_{U}W_1(y)$ by its value on the horizon in Eq.~\eqref{eq: W1 from horizon}.  It can then be pulled out of the $u$ integral,
    \begin{align}
    \label{eq: calculation W1 horizon}
    &W_{1,\mathcal{H}^+}(x)\notag
    \\
    &=-2r_{H}^{2}\kappa
    \int d\Omega \partial_{U}W_1(y)|_{\mathcal{H}^{+}}
    \int_{a_{0}\sqrt{T}}^{\infty}e^{-\kappa u}du\mathcal{E}_{\mathcal{H}^+}(x,y)\,\notag
    \\
    &=-2ir_{H}^{2}\kappa\int d\Omega\partial_{U}W_1(y)|_{\mathcal{H}^{+}}\sum_{\ell,m}\int_0^\infty d\omega \frac{1}{r_{H}\sqrt{4\pi\omega}}\notag
    \\
    &\times\int_{a_{0}\sqrt{T}}^{\infty}du e^{-\kappa u}\left(e^{-i\omega u}Y_{\ell m}(\Omega)f^{\mathrm{up} *}_{\omega\ell m}(x)-\text{c.c.}\right),
\end{align}
where in the second step we use the explicit form of $\mathcal{E}_{\mathcal{H}^+}$ given by Eq.~\eqref{eq: define Ehorizon}.  
We may now perform the $u$ integral as
\begin{align}
    \int_{a_{0}\sqrt{T}}^{\infty}e^{(-\kappa -i\omega)u}du
    =\left[\frac{e^{(-\kappa -i\omega)u}}{-\kappa-i\omega}\right]_{a_{0}\sqrt{T}}^{\infty} \to 0
\end{align}
at large $T$.  The same conclusion holds for the complex conjugate part of Eq.~\eqref{eq: calculation W1 horizon}, and we conclude that $W_{1,\mathcal{H}^+}$ vanishes as $T \to \infty$.  In essence, the horizon contribution to the late-time one-point function vanishes because the integration region shrinks to zero physical size as $T \to \infty$.  Because the initial data for the one-point function is smooth, there is no contribution from this shrinking region.  By contrast, the two-point function initial data is not smooth, and its Hadamard singularity will propagate to infinity as the Hawking radiation.

Now we turn to the infinity contribution \eqref{eq: W1 from infinity}, which involves a $v$-integral from $v=c_0 \sqrt{T}$ to $v=\infty$.  This is a large physical region as $T \to \infty$, but it also approaches large $r$, where we assume that the state is Minkowski (assumption (ii) of Sec.~\ref{sec:setup}).  The Minkowski one-point function vanishes, and we assume in particular that the initial state $W_1$ approaches this vanishing value sufficiently rapidly for $\pd_v(r W_1) \to 0$ (i.e., no initial radiation is allowed).\footnote{Since we only require the vanishing of the $v$-derivative of the radiative part of the field, we could in fact allow initial \textit{outgoing} radiation.  Further discussion is given in Sec.~\ref{sec:stationary} below.}  Thus $W_{\rm 1,far}(x)$ and hence the full one-point function vanishes at late times,
\begin{align}
    \label{eq: late time W1}
    W_{1}(x) \to 0 \textrm{ as } T \to \infty.
\end{align}
By contrast, the initial two-point function does not vanish at infinity, and it will propagate to late times and contribute to the late-time state.

\subsection{Two-point function}

We now consider the two-point function $W_2(x_1,x_2)=W^T_2(x_1,x_2)+W_1(x_1)W_1(x_2)$.  Plugging into the Kirchhoff formula Eq.~\eqref{eq: n point W}, the $W_1(x_1)W_1(x_2)$ part vanishes at late times by the vanishing of the one-point function already shown.  For the truncated piece $W^T_2$, we remark that the formula involves double-integration over $N_{\mathcal H^+}$, double-integration over $N_{\rm far}$, together with ``cross terms'' involving the integral over $N_{\mathcal H^+}\times N_{\rm far}$.  However, the cross-term contribution evaluates $W^T_2(y_1,y_2)$ at spacelike-separated points that become increasingly distant as $T \to \infty$ and hence vanishes by assumption (iii) of Sec.~\ref{sec:setup}.  Thus $W_{2}(x_{1},x_{2})$ may be written
\begin{align}
    \label{eq: two point function}
 \lim_{T \to \infty}  &  W_{2}(x_{1},x_{2})  = \lim_{T \to \infty}  W_2^T(x_1,x_2) \notag \\ & = W_{2,\mathcal{H}^+}(x_{1},x_{2})+ W_{2,\rm far}(x_{1},x_{2}),
\end{align}
where $W_{2,\mathcal{H}^+}(x_{1},x_{2})$ and $ W_{2,\rm far}(x_{1},x_{2})$ are given by 
\begin{align}
    \label{eq: W from horizon}
    &W_{2,\mathcal{H}^+}(x_{1},x_{2})\notag
    \\
    &=4\int_{a_{0}\sqrt{T}}^{\infty}du_{1}r_H^2 \int d\Omega_{1}
    \int_{a_{0}\sqrt{T}}^{\infty}du_{2} r_H^2\int d\Omega_{2}\,\notag
    \\
    &\hspace{1cm}\times \mathcal{E}_{\mathcal{H}^+}(x_{1},y_{1})\mathcal{E}_{\mathcal{H}^+}(x_{2},y_{2})\,
    \partial_{u_{1}}\partial_{u_{2}}W_{2}(y_{1},y_{2}),
    \\
    \label{eq: W from far}
    &W_{2,\rm far}(x_{1},x_{2})\notag
    \\
    &=4\int_{c_{0}\sqrt{T}}^{\infty}dv_{1}\int d\Omega_{1}
    \int_{c_{0}\sqrt{T}}^{\infty}dv_{2}  \int d\Omega_{2}\,\notag
    \\
    &\hspace{.5cm}\times \mathcal{E}_{\rm far}(x_{1},y_{1})\mathcal{E}_{\rm far}(x_{2},y_{2})\,
    \partial_{v_{1}}\partial_{v_{2}}\left[r_1r_2W_{2}(y_{1},y_{2})\right],
\end{align}
with the large-$T$ limit implicit.

First, consider the horizon contribution~\eqref{eq: W from horizon}.  As $T\to\infty$, the integration region is increasingly concentrated near the horizon.  Every pair of points in this region is connected by a unique geodesic, so we may use the Hadamard form \eqref{eq:scalar_hadamard_parametrix} there,
\begin{align}
    & W_{2}(y_1,y_2)\notag
    \\
    & =
        \frac{1}{8\pi^2}
        \left[
        \frac{U(y_1,y_2)}{\sigma_\epsilon(y_1,y_2)}
        +
        V(y_1,y_2)\log \sigma_\epsilon(y_1,y_2)
        \right]\notag
        \\
        &\qquad+
        R(y_1,y_2).
        \label{eq:scalar_hadamard_parametrix_main}
\end{align}
In this expression, $U$,$V$,$R$ are smooth spacetime biscalars and $\sigma_\epsilon$ is the regulated world function (one-half the squared geodesic distance) defined in Eq.~\eqref{eq: define sigma epsilon}.  We see that there is a $1/\sigma$ singularity, a $\log \sigma$ singularity, and a smooth remainder $R$.  The singular behavior is essential since a smooth integrand would give vanishing contribution at late times (the integration region shrinks to zero physical size as $T \to \infty$, as already noted to show the horizon contribution to the one-point function vanishes).  We will see that the contribution comes entirely from the leading $1/\sigma$ singularity.

To express $\sigma_{\epsilon}(y_{1},y_{2})$ in a convenient way, let us write the Schwarzschild metric using the Kruskal coordinates \eqref{eq: define Kruskal} as
\begin{align}
    \label{eq:Sch metric Kruskal}
    ds^2=-\frac{32M^3}{r}e^{-\frac{r}{2M}}dU\,dV+r^2 d\Omega^2.
\end{align}
The metric near the future horizon (i.e. $U=0$) may be approximated by 
\begin{align}
    \label{eq:Sch metric near the horizon}
    ds^{2}=-CdUdV+r_{H}^2d\Omega^2,
\end{align}
where $C=16M^2 e^{-1}>0$ is a constant.  For this simple metric, the squared geodesic distance is just $-C\Delta U\Delta V + \gamma^2 r_H^2$, where $\Delta U$ and $\Delta V$ are the coordinate differences between two points, while $\gamma$ is the sphere angle between them.  Using $U+V$ for the time function in the $i \epsilon$ prescription in \eqref{eq: define sigma epsilon}, we have
\begin{align}
    \label{eq: sigma Sch metric near horizon}
    \sigma_{\epsilon}(y_1,y_2)&=-\frac{C}{2}(V_1-V_2-i\epsilon)(U_1-U_2-i\epsilon) \notag \\
    &+\frac{1}{2} r_{H}^2 \gamma^{2}(\Omega_1,\Omega_2)
\end{align}
where $\gamma(\Omega_1,\Omega_2)$ is the angle between $\Omega_1$ and $\Omega_2$.

In the Kirchhoff integral \eqref{eq: W from horizon}, both points of $W_2$ are evaluated on the same constant-$v$ surface.  Such a surface has constant $V$ as well, so we may set $V_1=V_2$, giving
\begin{align}
    \sigma_\epsilon|_{N_{\mathcal{H}_+}} =\frac{C}{2} i \epsilon (U_1-U_2-i\epsilon) +\frac{1}{2} r_{H}^2 \gamma^{2}(\Omega_1,\Omega_2).
\end{align}

Since $\pd_{u_1}\pd_{u_2} W_2(y_1,y_2)$ appears in the integral (with derivatives at fixed $v$), the important quantity is
\begin{align}
    \label{eq: deldelW}
       & \left.\pd_{u_1} \pd_{u_2}\left(\frac{1}{\sigma_\epsilon}\right)\right|_{N_{\mathcal{H}_+}} = \kappa^2 U_1 U_2 \pd_{U_1} \pd_{U_2}\frac{1}{\sigma_\epsilon|_{N_{\mathcal{H}_+}}}\notag
    \\
    &=\frac{C^2\kappa^2 U_1 U_2 \epsilon^2}{2\left(i \epsilon\frac{C}{2}(U_1-U_2-i\epsilon)+\frac{1}{2}r_{H}^2\gamma^2(\Omega_1,\Omega_2)\right)^3}.
\end{align}
As $\epsilon \to 0$, this expression vanishes when $\Omega_1 \neq \Omega_2$ and diverges when $\Omega_1 = \Omega_2$, so it must be proportional to a delta function (possibly with derivatives as well). To find the delta-function description, let $\Omega_1$ be the pole (so that $\gamma$ is the polar angle), multiply the RHS of \eqref{eq: deldelW} by a test function $f(\gamma,\phi)$, and integrate over $\Omega_2$ using $d\Omega_2=\sin \gamma d\gamma d\phi_2$.  Denoting this integral by $I$, a change of variables to $x=r_H^2 \gamma^2/(2\epsilon)$ gives 
\begin{align}
    I= \frac{\pi C^2 \kappa^2 U_1 U_2}{r_H^2} \int_0^{r_H^2 \pi^2/(2\epsilon)}\frac{\bar{f}(\gamma)\sin \gamma/\gamma}{(x+ib)^3}dx,
\end{align}
where $b=(C/2)(U_1-U_2- i\epsilon)$ and $\bar{f}=(\int f d\phi)/2\pi$ is the azimuthal average of $f$.  Since $\gamma=\sqrt{2\epsilon x}/{r_H}$, the numerator of the integrand tends to $\bar{f}(0)$, which is just $f$ evaluated on the pole, i.e., $f(\Omega_1)$.  The integral may then be evaluated as
\begin{align}
    I & = \frac{-\pi C^2 \kappa^2 U_1 U_2}{2 b^2 r_H^2} f(\Omega_1),
\end{align}
and using $b=(C/2)(U_1-U_2- i\epsilon)$, we have established that
\begin{align}\label{eq: d of 1/sigma}
    \left.\pd_{u_1} \pd_{u_2}\left(\frac{1}{\sigma_\epsilon}\right)\right|_{N_{\mathcal{H}_+}} \! \! \! = \frac{-2\pi \kappa^2 U_1 U_2}{(U_1-U_2 - i \epsilon)^2 r_H^2} \delta(\Omega_1,\Omega_2),
\end{align}
where $\delta(\Omega_1,\Omega_2)$ is the delta function on the sphere.

After differentiating the Hadamard form \eqref{eq:scalar_hadamard_parametrix_main}, the most singular piece consists of \eqref{eq: d of 1/sigma}  multiplied by a factor of $U(y_1,y_2)/(8\pi^2)$.  However, in this context we may actually replace $U$ by its coincidence limit $U(y_1,y_1)=1$.  The $V$ coordinates are already at coincidence since both are evaluated on the same constant-$V$ surface, and the $U$ coordinates are both very small since we are near the horizon $U=0$.  Finally, the angular coordinates are the same because of the delta function in \eqref{eq: d of 1/sigma}.  Thus we have the key result
\begin{align}\label{eq:deldelW 1/(U-U')^2}
    \pd_{u_1} \pd_{u_2} W_2|_{N_{\mathcal{H}_+}} & = -\frac{\kappa^2 U_1U_2}{4\pi r_{H}^2}\frac{\delta(\Omega_1,\Omega_2)}{(U_1-U_2-i\epsilon)^2} \notag \\
    & \qquad + \textrm{ (less singular terms).}
\end{align}
We will see that this leading singularity produces a finite result, suggesting that the less singular terms contribute nothing and may be dropped (a fact that is straightforward to verify with direct calculation).

For physical insight as well as preparation for computation, it is useful to express this singular piece in terms of $u_1$ and $u_2$ as
\begin{align}
    & \pd_{u_1} \pd_{u_2} W_2|_{N_{\mathcal{H}_+}} = -\frac{\kappa^2}{16\pi r_{H}^2}\frac{\delta(\Omega_1,\Omega_2)}{\sinh^2\left(\frac{\kappa}{2}(u_1-u_2-i\epsilon)\right)} \notag \\
    & = \frac{\delta(\Omega_1,\Omega_2)}{4\pi r_{H}^2}
    \int_{-\infty}^{+\infty}d\omega\,
    \frac{\omega}{1-e^{-\beta_H\omega}}\,
    e^{-i\omega(u_1-u_2-i\epsilon)}.\label{eq: del del W horizon fourier} 
\end{align}
where it is understood that only the leading singularity \eqref{eq:deldelW 1/(U-U')^2} is kept, and we have introduced
\begin{align}
    \label{eq: define beta}
    \beta_{H}=\frac{2\pi}{\kappa}.
\end{align}

Eq.~\eqref{eq: del del W horizon fourier} demonstrates a first hint of thermal behavior in the near-horizon correlations expressed in terms of far-adapted time-coordinate $u$.  These become true thermal factors when propagated to late times via the Kirchhoff integral~\eqref{eq: W from horizon}.  Since the horizon propagator $\mathcal{E}_{\mathcal{H}^+}$ \eqref{eq: define Ehorizon} involves only the ``up'' modes, the result will involve only these modes.  After plugging Eq.~\eqref{eq: del del W horizon fourier} into Eq.~\eqref{eq: W from horizon} and completing various integrals (see Appendix~\ref{app: detailed calculations horizon} for details), we obtain
\begin{align}
    \label{eq: W horizon part}
   &W_{2,\mathcal{H}^+}(x_1,x_2) =
    \sum_{\ell, m}\int_0^\infty d\omega
    \Bigg[
        \frac{f^{\rm up}_{\omega\ell m}(x_1)
        f^{{\rm up}*}_{\omega\ell m}(x_2)}{1-e^{-\beta_H\omega}}\,
        \notag \\ & \qquad \qquad \qquad \qquad +
        \frac{ f^{{\rm up}*}_{\omega\ell m}(x_1)
        f^{\rm up}_{\omega\ell m}(x_2)}{e^{\beta_H\omega}-1}\,
    \Bigg] .
\end{align}

Now consider the contribution from infinity~\eqref{eq: W from far}, which involves $\pd_{v_1}\pd_{v_2}W_2(y_1,y_2)$ at large $r$ with fixed $u$.  Our assumption (ii) is that the initial state approaches the Minkowski vacuum at large $r$, so we must compute the behavior of this specific quantity for the Minkowski vacuum.  This calculation is completed in Appendix~\ref{app: derivation of del del past scri}, resulting in Eq.~\eqref{eq: del del M infinity Minkowski}.  We therefore assume that this formula holds in the far region $N_{\rm far}$ on our initial surface,
 \begin{align}
    \label{eq: del del W infinity fourier}
    &\partial _{v_{1}}\partial _{v_{2}}\left[r_{1}r_{2}W_2(y_{1},y_{2})\right]_{N_{\rm far}}\notag
    =-\frac{1}{4\pi}\frac{\delta(\Omega_{1},\Omega_{2})}{(v_{1}-v_{2}-i\epsilon)^2},\notag
    \\
    &=
    \frac{\delta(\Omega_1,\Omega_2)}{4\pi}
    \int_0^\infty d\omega\,
    \omega\,e^{-i\omega(v_1-v_2-i\epsilon)},
\end{align}
Eq.~\eqref{eq: del del W infinity fourier} may be compared with the analogous expression \eqref{eq: del del W horizon fourier} near the horizon.  

We may then plug Eq.~\eqref{eq: del del W infinity fourier} into Eq.~\eqref{eq: W from far} to propagate to late times.  Since the infinity propagator $\mathcal{E}_{\rm far}$ \eqref{eq: define Einfinity} involves only the ``in'' modes, the result will involve only these modes.  After plugging Eq.~\eqref{eq: del del W infinity fourier} into Eq.~\eqref{eq: W from far} and completing various integrals (see Appendix~\ref{app: detailed calculations infinity} for details), we obtain
\begin{align}
    \label{eq: W null infinity part}
   W_{2,\rm far}(x_1,x_2)
    =
    \sum_{\ell, m}
    \int_0^\infty d\omega\,
    f^{\rm in}_{\omega\ell m}(x_1)
    f^{{\rm in}*}_{\omega\ell m}(x_2) .
\end{align}

Then, combining Eqs.~\eqref{eq: W horizon part} and \eqref{eq: W null infinity part} gives the full late-time two-point function $W_{2}(x_1,x_2)$ to be \footnote{We do not show the regulator $\epsilon$ explicitly in Eq.~\eqref{eq: Unruh two point fucntion}, but it is understood as being regulated according to Eqs.~\eqref{eq: W2 horizon appendix} and \eqref{eq: W2 infinity appendix}.}
\begin{widetext}
    \begin{align}
    \label{eq: Unruh two point fucntion}
  W_{2}(x_1,x_2) &= \sum_{\ell, m}\int_0^\infty d\omega\, f^{\rm in}_{\omega\ell m}(x_1) f^{{\rm in}*}_{\omega\ell m}(x_2)
  + \sum_{\ell, m}\int_0^\infty d\omega\,
  \Bigg[
  \frac{
  f^{\rm up}_{\omega\ell m}(x_1)
  f^{{\rm up}*}_{\omega\ell m}(x_2)
  }{1-e^{-\beta_H\omega}}
  +
  \frac{
  f^{{\rm up}*}_{\omega\ell m}(x_1)
  f^{\rm up}_{\omega\ell m}(x_2)
  }{e^{\beta_H\omega}-1}
  \Bigg] .
\end{align}
\end{widetext}
This is precisely the Unruh state two-point function (e.g. \cite{Akhmedov:2020ryq,Hodgkinson:2014iua}).  

\subsubsection{Hawking radiation}

Before proceeding to higher-point functions, we briefly review the derivation of Hawking radiation from the Unruh state, in order that our paper may serve as a self-contained derivation of the Hawking effect.  A simple two-state monopole (Unruh-DeWitt) detector (e.g. \cite{Birrell:1982ix}) with energy gap $\Omega>0$ has a detection rate proportional to 
\begin{align}\label{eq:Unruh-DeWitt}
    \dot{\mathcal{F}} = \int_{-\infty}^\infty ds e^{-i \Omega s} W_2(x(\tau),x(\tau-s)),
\end{align}
where $\tau$ is its proper time.  For a stationary detector at radius $r$, we have $\tau=\alpha t$ where $\alpha=\sqrt{1-2M/r}$ is the redshift factor.  Since our modes have time-dependence $e^{-i \omega t}$, a term of the form $f(x_1)f^*(x_2)$ has time-dependence $e^{-i \omega(t_1-t_2)}$.  In particular, the first two terms of Eq.~\eqref{eq: Unruh two point fucntion} (the ``in'' term and the first ``up'' term) involve modes $e^{-i \omega(t_1-t_2)}$ for \textit{positive} $\omega$.  Plugged into the detection rate
\eqref{eq:Unruh-DeWitt}, we have an $s$-integral of $e^{-i \Omega s}e^{-i\omega s/\alpha}$, resulting in $\delta(\omega+\alpha \Omega)$.  Since only positive $\omega$ is present, they contribute nothing to the excitation rate. 

However, the last term in Eq.~\eqref{eq: Unruh two point fucntion} has the complex-conjugate structure $f(x_1)^*f(x_2)$ and has time-dependence $e^{+i \omega(t_1-t_2)}$.  Plugged into the detection rate
\eqref{eq:Unruh-DeWitt}, we then have an $s$-integral of $e^{-i \Omega s}e^{+i\omega s/\alpha}$, resulting in $\delta(\omega-\alpha\Omega)$.  Thus the detector responds at the frequency $\omega$ matching its redshifted energy gap $\alpha \Omega$: the Hawking radiation.  More precisely, from Eq.~\eqref{eq: Psi up} we have
\begin{align}
    \dot{\mathcal{F}}(\Omega) = \frac{1}{8 \pi r^2 \Omega}\sum_{\ell=0}^{\infty}(2 \ell+1) \frac{|\Psi^{\rm up}_{\alpha \Omega, \ell}(r)|^2}{e^{\beta_H \alpha \Omega}-1}.
\end{align}
For a distant observer $r \to \infty$, we have $\alpha\to 1$ and $\Psi^{\rm up} \to \tau^{\rm up} e^{i \omega r^*}$, and the detection rate becomes
\begin{align}
    \dot{\mathcal{F}}(\Omega) = \frac{1}{8 \pi r^2 \Omega}\sum_{\ell=0}^{\infty}(2 \ell+1) \frac{|\tau^{\rm up}_{\Omega \ell}|^2}{e^{\beta_H \Omega}-1}.
\end{align}
Given the appearance of the up-mode transmission coefficient $|\tau^{\rm up}_{\omega \ell}|^2$ (sometimes called a ``greybody factor''), the natural interpretation is that the thermal radiation originated near the horizon and propagated to infinity.

\subsection{Higher-point functions}

To complete the derivation of the universality of the Unruh state at late times, we must also show that all higher $n$-point functions approach their Unruh values.  The Unruh state is quasi-free \cite{Dappiaggi:2009fx}, meaning that its truncated $n$-point functions $W_n^T$ (App.~\ref{app:trunc}) vanish for $n \geq 3$.  We therefore must show that the truncated $n$-point functions all vanish at late times in our setup.

Since the truncated $n$-point function satisfies the KG equation in each argument, we may use the Kirchhoff formula \eqref{eq: n point W} with $W_n$ replaced by $W_n^T$.  The cross-terms involving the integration over both $N_{\mathcal H^+}$ and $N_{\rm far}$ will vanish due to the assumption  (iii) of decaying correlations at spacelike separation.  
For the term solely involving the integration over $N_{\mathcal H^+}$, we use the fact that $W^{T}_n$ is smooth \cite{Sanders_2009}; the shrinking integration region guarantees that its contribution vanishes at late times, as for the one-point function (see Eq.~\eqref{eq: calculation W1 horizon}).  For the term that only involves the integration over $N_{\rm far}$, we use the assumption (ii) that our state is initially asymptotically Minkowski, so that its truncated $n$-point functions vanish asymptotically for $n \geq 3$.  As with the one-point function, we assume that the decay is rapid enough for there to be no contribution from the far region. Therefore, all truncated $n$-point functions ($n\geq 3$) vanish at late times, completing the argument that the full quantum state approaches the Unruh state. 

\section{Characterization of stationary states}\label{sec:stationary}

The Unruh state was originally defined as the vacuum state in a Fock space construction using annihilation operators defined to have special properties on past null infinity and the past horizon.  Given its physical importance, it would be nice to have a definition that is more physically intuitive.  As a universal end state from generic initial data, one expects it to also be the unique stationary state with certain properties.   In particular, we expect it to be the unique state that is stationary, regular on the future horizon, and Minkowski-like at infinity.  However, it cannot be exactly the Minkowski vacuum at infinity, since it contains a steady flux of outgoing radiation.

The ``right'' condition at infinity is partially a matter of taste, but one approach is simply to look at the properties used in our derivation.  For simplicity we assumed that all $n$-point functions rapidly approach their Minkowski values at the early-time limit of future null infinity (i.e., $\mathscr{I}^+_-$).  However, in the calculation we worked on the $u=u_0$ surface at finite initial retarded time $u_0$ (i.e., on an outgoing null surface approaching a cut of $\mathscr{I}^+$), and only required the specific quantities appearing in Kirchhoff formulation to approach their Minkowski limits:\footnote{We implicitly assume that the corrections decay rapidly enough to guarantee no contribution from the intermediate scaling chosen to define the edge of the far region.}
\begin{align}
    \pd_v(rW_1(x)) & \to 0 \label{eq: W1inf} \\
    \pd_{v_1} \pd_{v_2}(r_1 r_2 W_2(x_1,x_2)) & \to \frac{-\delta(\Omega_1,\Omega_2)}{4\pi(\Delta v-i\epsilon)^2}, \label{eq: W2inf}
\end{align}
as well as
\begin{align}
     \pd_{v_1}\dots \pd_{v_n} &(r_1\dots r_nW^T_n(x_1,\dots,x_n)) \to  0. \label{eq: Wninf}
\end{align}
for $n \geq 3$.  The derivatives are taken at fixed $u_j$, and the limits are taken
with $v_j=q+s_j$ as $q\to\infty$, holding the offsets $s_j$ fixed.

At large $r$, ingoing radiation is characterized by a function of $v$, while outgoing radiation is characterized as a function of $u$.  Since the assumptions \eqref{eq: W1inf}--\eqref{eq: Wninf} involve $v$-derivatives at fixed $u$, an arbitrary function of $u$ is in fact allowed.  That is, our assumptions allow the presence of outgoing radiation at $\mathscr{I}^+$ on the initial surface.  In particular, they allow the Unruh state itself, as is easy to check from the explicit formula \eqref{eq: Unruh two point fucntion}.  We can regard \eqref{eq: W1inf}--\eqref{eq: Wninf} as a statement of ``no incoming radiation.''

We can now give a simple characterization of the Unruh state.  Suppose
that a state is stationary, is regular on the future horizon, and has the correlators satisfying 
\eqref{eq: W1inf}--\eqref{eq: Wninf} at $\mathscr{I}^+$.  We retain the same
assumptions about decay of correlations and falloff of the initial
data as in our late-time calculation.  Choose any collection of
exterior points $x_j=(t_j,r_j,\Omega_j)$, and translate them all
forward by the same Schwarzschild time $T$, writing
$x_j(T)=(t_j+T,r_j,\Omega_j)$.  By stationarity,
\begin{align}
 W_n(x_1,\ldots,x_n)
 = W_n(x_1(T),\ldots,x_n(T))
\end{align}
for every $T$.  On the other hand, we have just calculated the
large-$T$ limit of the right-hand side for any state satisfying our
assumptions: It is the Unruh correlation function
$W_n^{\rm U}(x_1,\ldots,x_n)$.  Since the left-hand side is independent
of $T$, it must already have this value.  Thus, within the class of states obeying our clustering and falloff
assumptions, the Unruh state is the unique stationary state that is
regular on the future horizon and has no incoming radiation in the
sense of \eqref{eq: W1inf}--\eqref{eq: Wninf}.

Other reasonable stationary states can be constructed by sending in radiation.  For an incoming thermal bath at inverse temperature $\beta_{\rm in}$, Eq.~\eqref{eq: W2inf} would be replaced by
\begin{align}
 &\partial_{v_1}\partial_{v_2}
   \left(r_1r_2 W_2(x_1,x_2)\right)
 \notag\\
 &\qquad\to
 \frac{\delta(\Omega_1,\Omega_2)}{4\pi}
 \int_{-\infty}^{\infty} d\omega\,
 \frac{\omega\,e^{-i\omega(v_1-v_2-i\epsilon)}}
      {1-e^{-\beta_{\rm in}\omega}}, 
\end{align}
as may be derived by repeating the calculation of App.~\ref{app: derivation of del del past scri} for a thermal state.  Notably, the form is nearly identical to the horizon limit of a generic state \eqref{eq: del del W horizon fourier}.  The full two-point function can then be calculated by the same argument of the main text, with only the infinity portion needing modification.  The result has the form of Eq.~\eqref{eq: Unruh two point fucntion}, except with 
the ``in'' modes now thermally populated at inverse temperature
$\beta_{\rm in}$, in addition to the ``up'' modes thermally populated at
$\beta_H$.  When these temperatures differ, the state is stationary
and carries a net energy flux.  When $\beta_{\rm in}=\beta_H$, both
families have the same thermal population, and we recover the equilibrium (Hartle--Hawking) state in the Schwarzschild exterior.

\section*{Acknowledgements}

It is a pleasure to thank Paul Anderson for many helpful conversations.  This work was supported by grants from the Simons Foundation (MPSCMPS-00001470) and the National Science Foundation (PHY-2513082).

\appendix

\section{General properties of the $n$-point functions}

In this appendix we briefly review some properties of $n$-point functions in quantum field theory in curved spacetime.

\subsection{Hadamard condition}
For two points $x$ and $x'$ in 3+1 dimensions linked by a unique geodesic, the Hadamard condition states that the two-point function takes the following form \cite{Juarez-Aubry:2019jbw}:
\begin{align}
    & W_{2}(x,x')\notag
    \\
    &=
        \frac{1}{8\pi^2}
        \left[
        \frac{U(x,x')}{\sigma_\epsilon(x,x')}
        +
        V(x,x')\log\!\left(
        \sigma_\epsilon(x,x')
        \right)
        \right]\notag
        \\
        &\qquad+
        R(x,x'),
        \label{eq:scalar_hadamard_parametrix}
\end{align}
where $R(x,x')$ is a state dependent smooth function, while $V(x,x')$ and $U(x,x')$ are state independent smooth functions. The quantity $\sigma_\epsilon(x,x')$ is given by 
\begin{align}
    \label{eq: define sigma epsilon}
     \sigma_\epsilon(x,x')
        =
        \sigma(x,x')
        +2i\epsilon\bigl(t(x)-t(x')\bigr)
        +\epsilon^2,
\end{align}
where \(\sigma(x,x')\) is Synge's world function (which is equal to one half of the squared geodesic distance) defined by \cite{Poisson:2011nh}
\begin{align}
    \label{eq:define Synge's function}
    \sigma(x,x')=\frac{1}{2}(\lambda_{1}-\lambda_{0})\int_{\lambda_{0}}^{\lambda_{1}}g_{\mu\nu}\frac{dx^{\mu}}{d\lambda}\frac{dx^{\nu}}{d\lambda}d\lambda,
\end{align}
where the integral is evaluated on the geodesic that connects $x$ and $x'$, and $\lambda$ is an affine parameter of the geodesic. The function $t(x)$ is a smooth time function that increases as $x$ is moved towards the future \cite{Moretti:2021pzz} and $\epsilon$ is an infinitesimal positive number introduced to regulate Eq.~\eqref{eq:scalar_hadamard_parametrix}.
The smooth function $U(x,x')$ is the square root of the so-called van Vleck-Morette determinant \cite{Decanini:2005eg}.  The only property we will need is that its coincidence limit is equal to $1$,
\begin{align}
    \label{eq: U(x,x)=1}
    \lim_{x\to x'}U(x,x')=1.
\end{align}

\subsection{Truncated $n$-point functions and quasifree states}\label{app:trunc}
The first three truncated $n$-point functions \cite{Hollands:2001qe} are given by
\begin{align}
    &W_{1}^{T}(x_{1})=W_{1}(x_{1})
    \\
    \label{eq: define W2T}
    &W_{2}^{T}(x_{1},x_{2})=W_2(x_{1},x_{2})-W_{1}(x_{1})W_{1}(x_{2})
    \\
    &W_{3}^{T}(x_{1},x_{2},x_{3})=W_{3}(x_{1},x_{2},x_{3})\notag
    \\
    &-W_{1}(x_{1})W_2(x_{2},x_{3})
    -W_{1}(x_{2})W_2(x_{1},x_{3})\notag
    \\
    &-W_{1}(x_{3})W_2(x_{1},x_{2})
    +2W_{1}(x_{1})W_{1}(x_{2})W_{1}(x_{3})
\end{align}
The rest are defined similarly. The truncated $n$-point functions encode the correlations that cannot be expressed by the lower-order correlation functions. In particular, when all the truncated $n$-point functions except for $n=2$ vanish, the state is said to be \textit{quasifree}. Such a state is completely characterized by its two-point function.

An important property of generic truncated $n$-point functions is that they are smooth everywhere, including the coincident limit ($x_{1},x_{2},\cdots,x_{n}\to x$), for $n\neq 2$ \cite{Sanders_2009}.

\section{Mode decomposition of $E(x,y)$}\label{sec: mode decomposition}
A convenient way of writing $E(x,y)$ is to decompose it using the mode functions. 
First, for a \textit{complex} solution to the KG equation, define the Klein--Gordon product (e.g., \cite{Hollands:2014eia,Wald:1975kc}) by
\begin{equation}
(\varphi_1,\varphi_2)_{\mathrm{KG}}
=
i\int_{\Sigma}
\left(
\varphi_1^{*}\nabla_n\varphi_2
-
\varphi_2\nabla_n\varphi_1^{*}
\right)d\Sigma.
\end{equation}
Then, we choose a complete set of positive-frequency solutions $\{\varphi_i\}$ as
\begin{align}
(\varphi_i,\varphi_j)_{\mathrm{KG}}=&\delta_{ij},
\\
(\varphi_i^{*},\varphi_j^{*})_{\mathrm{KG}}=&-\delta_{ij},
\\
(\varphi_i,\varphi_j^{*})_{\mathrm{KG}}=&0.  
\end{align}
Here, the term ``positive frequency'' only means that $(\varphi_i,\varphi_j)_{\mathrm{KG}}$ is positive (e.g., \cite{Wald:1995yp}). No notions of time coordinate or timelike Killing field are used here. 
The index \(i\) may include both discrete and continuous labels.

Since $\{\varphi_{i}\}$ is a complete set, one can write any solution $F(x)$ to the KG equation as a linear combination of the mode functions:
\begin{equation}
F(x)=\sum_i\left[(\varphi_i,F)_{\mathrm{KG}}\varphi_i(x)-(\varphi_i^{*}, F)_{\mathrm{KG}}\varphi_i^{*}(x)
\right].
\end{equation}
Since $E(x,y)$ solves the KG equation, consider $F(x)=E(x,y)$ and use Kirchhoff's formula \eqref{eq:Kirchhoffs-formula} to compute $(\varphi_i,F)_{\mathrm{KG}}$. 
Using the fact that $E(x,y)$ is antisymmetric \eqref{eq:E(x,y)-antisymmetric}, we obtain
\begin{align}
&(\varphi_i,E)_{\mathrm{KG}}\notag
\\
&=
i\int_{\Sigma}
\left(
\varphi_i^{*}(x)\nabla_n E(x,y)-
E(x,y)\nabla_n\varphi_i^{*}(x)
\right)d\Sigma_x\notag
\\
&=-i\int_{\Sigma}
\left(
\varphi_i^{*}(x)\nabla_n E(y,x)-
E(y,x)\nabla_n\varphi_i^{*}(x)
\right)d\Sigma_x\notag
\\
&=
-i \varphi_i^{*}(y),
\end{align}
and similarly
\begin{align}
    (\varphi_i^{*},E)_{\mathrm{KG}}
&=
-i \varphi_i(y).
\end{align}
Therefore, $E(x,y)$ is given in terms of the mode functions as
\begin{equation}
\label{eq:E(x,y)-mode}
E(x,y)=-i\sum_i\left[\varphi_i(x)\varphi_i^{*}(y)-\varphi_i^{*}(x)\varphi_i(y)\right] .
\end{equation}
Notice that, although the mode functions $\varphi_{i}$ are complex, $E(x,y)$ is real and purely classical. 
It is also worth repeating that the presence and choice of modes are thus totally auxiliary; it helps write $E(x,y)$ in a more convenient way, but it plays no further role in Eq.~\eqref{eq:E(x,y)-mode}. 

\section{Minkowski vacuum in the far limit}\label{app: derivation of del del past scri}

In this appendix we derive a formula for a particular quantity in the Minkowski vacuum. The Minkowski two-point function is given by
\begin{equation}
    \label{eq: W Minkowski}
    W_M(y_1,y_2)
    =
    \frac{1}{4\pi^2}
    \frac{1}{ \left(-(\Delta t-i\epsilon)^2
    +
    |\Delta \mathbf y|^2 \right)},
\end{equation}
where $\Delta t=t_1-t_2$, $\Delta \mathbf{y}=\mathbf{y}_1-\mathbf{y}_2$ and $\epsilon>0$ is the regulator.  We will instead work in double-null coordinates,
\begin{align}
    \label{eq: x x' Minkowski coords}
     y_1=(v_1,u_1,\Omega_1),
    \qquad
    y_2=(v_2,u_2,\Omega_2),
\end{align}
where $v=t+r$, $u=t-r$ with $r=|\mathbf{y}|$ and $\Omega$ denoting the angular coordinates. Then Eq.~\eqref{eq: W Minkowski} may be written as
\begin{align}
    &W_M(y_1,y_2)
    \notag
    \\
    &=
    \frac{1}{4\pi^2} \frac{1}{-\left(\Delta v-i\epsilon)(\Delta u-i\epsilon)+2 r_1 r_2 (1-\cos\gamma\right)}
    \label{eq: W Minkowski v u}
\end{align}
where $\Delta u=u_1-u_2$, $\Delta v=v_1-v_2$, and $\gamma$ is the angle between $\Omega_1$ and $\Omega_2$.  Our goal is to compute the limit
\begin{equation}
    \label{eq: r r' del del W}
    \lim_{\substack{v_{1}\to\infty\\ \Delta v\text{ fixed}}}\partial _{v_1}\partial _{v_2}\left[r_{1}r_{2}W_M(y_{1},y_{2})\right].
\end{equation}
By explicitly calculating the derivatives of Eq.~\eqref{eq: W Minkowski v u}, we find
\begin{align}
    &\partial _{v_{1}}\partial _{v_2}\left[r_1r_2W_M(y_1,y_2)\right]=
    \frac{(\Delta u-i\epsilon)^2}{16\pi^2}\notag
    \\
&\quad\times
\frac{
(\Delta v-i\epsilon)(\Delta u-i\epsilon)
-2r_1r_2(3+\cos\gamma)
}{
\left[
-(\Delta v-i\epsilon)(\Delta u-i\epsilon)
+2r_1r_2(1-\cos\gamma)
\right]^3
}.
\label{eq: del del rr'W gamma neq 0}
\end{align}
In the limit where $v_{1}\to\infty$ while holding $\Delta v$ fixed, $r_{1}$ and $r_{2}$ behave as
\begin{align}
    r_{1}\sim \frac{v_{1}}{2}, \quad r_{2}\sim \frac{v_{2}}{2}.
\end{align}
Since the denominator of Eq.~\eqref{eq: del del rr'W gamma neq 0} has a higher power of $r_{1}$ and $r_{2}$ than the numerator, Eq.~\eqref{eq: del del rr'W gamma neq 0} vanishes as long as $\gamma\neq 0$ (i.e. $\Omega_{1}\neq\Omega_{2}$). However, when $\gamma=0$ (i.e. $\Omega_{1}=\Omega_{2}$), Eq.~\eqref{eq: del del rr'W gamma neq 0} becomes
\begin{align}
      &\partial _{v_{1}}\partial _{v_{2}}\left[r_{1}r_{2}W_M(y_{1},y_{2})\right]\notag
    \\
    &=
    \frac{(\Delta u-i\epsilon)^2}{16\pi^2}
\frac{
(\Delta v-i\epsilon)(\Delta u-i\epsilon)
-8r_{1}r_{2}
}{
\left[
-(\Delta v-i\epsilon)(\Delta u-i\epsilon)
\right]^3
}.
\label{eq: del del rr'W gamma=0}
\end{align}
By taking the $v_{1}\to\infty$ limit, this expression diverges due to the appearance of $r_{1}r_{2}$ only in the numerator. 
This suggests that Eq.~\eqref{eq: del del rr'W gamma=0} is proportional to the sphere  delta function $\delta(\Omega_{1},\Omega_{2})$.

To find the distributional limit of Eq.~\eqref{eq: del del rr'W gamma neq 0},
let $\Omega_2$ be the pole, so that $\gamma$ is the polar angle. Multiply
the right-hand side by a smooth test function $f(\Omega_1)$ and integrate
over $\Omega_1$ using $d\Omega_1=\sin\gamma\,d\gamma\,d\phi_1$. Set
$R=r_1r_2$, $a=\Delta u-i\epsilon$, and $b=\Delta v-i\epsilon$.
Denoting the resulting integral by $I_R$, the change of variables
$x=2R(1-\cos\gamma)$ gives
\begin{align}
    I_R
    &= \frac{a^2}{16\pi}
    \int_0^{4R}
    \frac{ab/R-8+x/R}{(x-ab)^3}\,\bar f(\gamma)\,dx,
\end{align}
where $\bar f(\gamma)=(2\pi)^{-1}\int_0^{2\pi}
f(\gamma,\phi_1)\,d\phi_1$ is the azimuthal average of $f$.

As $v_1\to\infty$ with $\Delta v$, $u_1$, $u_2$, and $\epsilon>0$
fixed, $R\to\infty$. For each fixed $x$,
$\gamma=\arccos(1-x/(2R))$ tends to zero, so $\bar f(\gamma)$ tends to
$f(\Omega_2)$, the value of the test function at the pole.  We may then evaluate the integral as 
\begin{align}
    \lim_{R\to\infty} I_R
    &= -\frac{a^2}{2\pi}\,f(\Omega_2)
       \int_0^\infty \frac{dx}{(x-ab)^3} \notag\\
    &= -\frac{1}{4\pi b^2}\,f(\Omega_2).
\end{align}
Since this holds for every smooth test function $f$, we obtain
\begin{align}
    \label{eq: del del M infinity Minkowski}
    &\lim_{\substack{v_1\to\infty\\ \Delta v\text{ fixed}}}
    \pd_{v_1}\pd_{v_2}
    \left[r_1r_2 W_M(y_1,y_2)\right] \notag\\
    &\qquad =
    -\frac{1}{4\pi(\Delta v-i\epsilon)^2}\,
    \delta(\Omega_1,\Omega_2),
\end{align}
where the derivatives are taken at fixed $u_i,\Omega_i$ before the
limit, and $\delta(\Omega_1,\Omega_2)$ is the delta function with respect
to the area measure on the unit sphere.

\section{Derivation of the horizon and infinity contributions to the late-time two-point function}
In this appendix we present the calculations needed to derive Eqs.~\eqref{eq: W horizon part} and \eqref{eq: W null infinity part}, which are the contributions to the late-time two-point function from the horizon and infinity, respectively.
\label{app: detailed calculations}
\begin{widetext}
\subsection{Horizon part: Derivation of Eq.~\eqref{eq: W horizon part}}\label{app: detailed calculations horizon}
First, we consider the horizon contribution \eqref{eq: W from horizon}. 
By plugging Eqs.~\eqref{eq: define Ehorizon} and \eqref{eq: del del W horizon fourier} into Eq.~\eqref{eq: W from horizon}, we obtain
    \begin{align}
        &W_{2,\mathcal{H}^+}(x_{1},x_{2})\notag
        \\
    &=4\int_{a_{0}\sqrt{T}}^{\infty}du_{1}r_H^2 \int d\Omega_{1}
    \int_{a_{0}\sqrt{T}}^{\infty}du_{2} r_H^2\int d\Omega_{2}\, \frac{\delta(\Omega_1,\Omega_2)}{4\pi r_{H}^2}
    \int_{-\infty}^{\infty}d\omega\,
    \frac{\omega}{1-e^{-\beta_H\omega}}\,
    e^{-i\omega(u_1-u_2-i\epsilon)},\notag
    \\
    &\times i\sum_{\ell_1,m_1}\int_0^\infty \frac{ d\omega_1}{r_{H}\sqrt{4\pi \omega_1}}\left(Y_{\ell_1 m_1}(\Omega_1)e^{-i\omega_1 u_1}f^{\mathrm{up} *}_{\omega_1\ell_1 m_1}(x_1)-Y_{\ell_1 m_1}^{*}(\Omega_1)e^{i\omega_1 u_1}f^{\mathrm{up} }_{\omega_1\ell_1 m_1}(x_1)\right)\notag
    \\
    &\times 
    i\sum_{\ell_2,m_2}\int_0^\infty  \frac{d\omega_2}{r_{H}\sqrt{4\pi \omega_2}}\left(Y_{\ell_2 m_2}(\Omega_2)e^{-i\omega_2 u_2}f^{\mathrm{up} *}_{\omega_2\ell_2 m_2}(x_2)-Y_{\ell_2 m_2}^{*}(\Omega_2)e^{i\omega_2 u_2}f^{\mathrm{up} }_{\omega_2\ell_2 m_2}(x_2)\right)
    \\
    &=-\frac{1}{4\pi^2}\int_{a_{0}\sqrt{T}-T}^{\infty}ds_{1}\int d\Omega_{1}
    \int_{a_{0}\sqrt{T}-T}^{\infty}ds_{2} 
    \int_{-\infty}^{\infty}d\omega\,
    \frac{\omega}{1-e^{-\beta_H\omega}}\,
    e^{-i\omega(s_1-s_2-i\epsilon)},\notag
    \\
    &\times \sum_{\ell_1,m_1}\int_0^\infty \frac{ d\omega_1}{\sqrt{ \omega_1}}\left(Y_{\ell_1 m_1}(\Omega_1)e^{-i\omega_1 s_1}e^{-i\omega_1 T}f^{\mathrm{up} *}_{\omega_1\ell_1 m_1}(x_1)-Y_{\ell_1 m_1}^{*}(\Omega_1)e^{i\omega_1 s_1}e^{i\omega_1 T}f^{\mathrm{up} }_{\omega_1\ell_1 m_1}(x_1)\right)\notag
    \\
    &\times 
    \sum_{\ell_2,m_2}\int_0^\infty  \frac{d\omega_2}{\sqrt{ \omega_2}}\left(Y_{\ell_2 m_2}(\Omega_1)e^{-i\omega_2 s_2}e^{-i\omega_2 T}f^{\mathrm{up} *}_{\omega_2\ell_2 m_2}(x_2)-Y_{\ell_2 m_2}^{*}(\Omega_1)e^{i\omega_2 s_2}e^{i\omega_2 T}f^{\mathrm{up} }_{\omega_2\ell_2 m_2}(x_2)\right).
    \end{align}
    To obtain the second equality, we have canceled various factors, completed the $\Omega_2$ integral, and used the change of variables $u_{1}=T+s_1$ and $u_{2}=T+s_{2}$. 
    Here, the combination $e^{i\omega_j T}f^{\mathrm{up} }_{\omega_j\ell_j m_j}(x_j)$ ($j=1,2$) does \textit{not} depend on $T$. This can be verified by looking at the explicit form of the mode function~\eqref{eq: Edington Finkelstein mode}. Since the late time point $x_{j}$ can be written as
    \begin{align}
        x_{j}=(t_{0}^{j}+T,r_{0}^{j},\Omega^{j}_{0}),
    \end{align}
    the term $e^{i\omega_j T}f^{\mathrm{up} }_{\omega_j\ell_j m_j}(x_j)$ becomes
    \begin{align}
    \label{eq: up mode function late time}
        e^{i\omega_j T}f^{\mathrm{up} }_{\omega_j\ell_j m_j}(x_j)
        &= e^{i\omega_j T}
        \frac{1}{\sqrt{4\pi\omega_j}}\,
\frac{1}{r_0^j}Y_{\ell_j m_j}(\Omega_0^j)\,
 e^{-i\omega_j (t_0^j+T)}\Psi^{\rm up}_{\omega_j\ell_j}(r_0^j),\notag
 \\
 &=\frac{1}{\sqrt{4\pi\omega_j}}\,
\frac{1}{r_0^j}Y_{\ell_j m_j}(\Omega_0^j)\,
 e^{-i\omega_j t_0^j}\Psi^{\rm up}_{\omega_j\ell_j}(r_0^j),\notag
 \\
 &=f^{\mathrm{up} }_{\omega_j\ell_j m_j}(x_{0,j})
\end{align}  
where $x_{0,j}=(t_{0}^{j},r_{0}^{j},\Omega^{j}_{0})$. Thus, as we take $T\to\infty$, the lower limit of the $s_{j}$ integral range becomes $a_{0}\sqrt{T}-T\to-\infty$. Then, by rearranging the expression, we have
    \begin{align}
         &W_{2,\mathcal{H}^+}(x_{1},x_{2})\notag
         \\
         &=-\frac{1}{4\pi^2}\int d\Omega_{1}
    \int_{-\infty}^{\infty}d\omega\,
    \int_0^\infty d\omega_{1}
    \int_0^{\infty}d\omega_{2}
    \frac{\omega e^{-\epsilon \omega}}{1-e^{-\beta_H\omega}}\int_{-\infty}^{\infty}ds_{1}\int_{-\infty}^{\infty}ds_{2} \,\notag
    \\
    &\times \sum_{\ell_1,m_1} \frac{1}{\sqrt{ \omega_1}}\left(Y_{\ell_1 m_1}(\Omega_1)e^{-i(\omega_1+\omega) s_1}f^{\mathrm{up} *}_{\omega_1\ell_1 m_1}(x_{0,1})-Y_{\ell_1 m_1}^{*}(\Omega_1)e^{i(\omega_1-\omega) s_1}f^{\mathrm{up} }_{\omega_1\ell_1 m_1}(x_{0,1})\right)\notag
    \\
    &\times 
    \sum_{\ell_2,m_2}  \frac{1}{\sqrt{ \omega_2}}\left(Y_{\ell_2 m_2}(\Omega_1)e^{-i(\omega_2-\omega) s_2}f^{\mathrm{up} *}_{\omega_2\ell_2 m_2}(x_{0,2})-Y_{\ell_2 m_2}^{*}(\Omega_1)e^{i(\omega_2+\omega) s_2}f^{\mathrm{up} }_{\omega_2\ell_2 m_2}(x_{0,2})\right)
    \end{align}
    Completing the $s_{1}$ and $s_{2}$ integrals gives
 \begin{align}
      W_{2,\mathcal{H}^+}(x_{1},x_{2})&=-\int d\Omega_{1}
    \int_{-\infty}^{\infty}d\omega\,
    \int_0^\infty d\omega_{1}
    \int_0^{\infty}d\omega_{2}
    \frac{\omega e^{-\epsilon \omega}}{1-e^{-\beta_H\omega}} \,\notag
    \\
    &\times \sum_{\ell_1,m_1} \frac{1}{\sqrt{ \omega_1}}\left(Y_{\ell_1 m_1}(\Omega_1)\delta(\omega_1+\omega)f^{\mathrm{up} *}_{\omega_1\ell_1 m_1}(x_{0,1})-Y_{\ell_1 m_1}^{*}(\Omega_1)\delta(\omega_1-\omega)f^{\mathrm{up} }_{\omega_1\ell_1 m_1}(x_{0,1})\right)\notag
    \\
    &\times 
    \sum_{\ell_2,m_2}  \frac{1}{\sqrt{ \omega_2}}\left(Y_{\ell_2 m_2}(\Omega_1)\delta(\omega_2-\omega)f^{\mathrm{up} *}_{\omega_2\ell_2 m_2}(x_{0,2})-Y_{\ell_2 m_2}^{*}(\Omega_1)\delta(\omega_2+\omega)f^{\mathrm{up} }_{\omega_2\ell_2 m_2}(x_{0,2})\right).
 \end{align}
By expanding this expression, we can see that there are four terms. However, terms that contain $\delta(\omega_{1}-\omega)\delta(\omega_{2}+\omega)$ and $\delta(\omega_{1}+\omega)\delta(\omega_{2}-\omega)$ vanish since $\omega_{1}$ and $\omega_{2}$ are both positive, so that there is no choice of $\omega_{1}, \omega_{2}$, and $\omega$ that makes both arguments of the delta functions zero. On the other hand, the contributions from the factors $\delta(\omega_{1}-\omega)\delta(\omega_{2}-\omega)$ and $\delta(\omega_{1}+\omega)\delta(\omega_{2}+\omega)$ are nonzero. For the term containing $\delta(\omega_{1}-\omega)\delta(\omega_{2}-\omega)$, only positive $\omega$ contributes, while for the term containing $\delta(\omega_{1}+\omega)\delta(\omega_{2}+\omega)$, the contribution comes from $\omega<0$. 
Then
\begin{align}
     W_{2,\mathcal{H}^+}(x_{1},x_{2})&=\int d\Omega_{1}
    \int_{-\infty}^{0}d\omega\,
    \int_0^\infty d\omega_{1}
    \int_0^{\infty}d\omega_{2}
    \frac{\omega e^{-\epsilon \omega}}{1-e^{-\beta_H\omega}} \,\notag
    \\
    &\quad\times \sum_{\ell_1,m_1}  \sum_{\ell_2,m_2} \frac{\delta(\omega_1+\omega)\delta(\omega_2+\omega)}{\sqrt{ \omega_1\omega_2}}Y_{\ell_1 m_1}(\Omega_1)Y_{\ell_2 m_2}^{*}(\Omega_1)f^{\mathrm{up} *}_{\omega_1\ell_1 m_1}(x_{0,1})f^{\mathrm{up} }_{\omega_2\ell_2 m_2}(x_{0,2})\notag
    \\
    &+\int d\Omega_{1}
    \int_{0}^{\infty}d\omega\,
    \int_0^\infty d\omega_{1}
    \int_0^{\infty}d\omega_{2}
    \frac{\omega e^{-\epsilon \omega}}{1-e^{-\beta_H\omega}} \,\notag
    \\
    &\quad\times \sum_{\ell_1,m_1}  \sum_{\ell_2,m_2} \frac{\delta(\omega_1-\omega)\delta(\omega_2-\omega)}{\sqrt{ \omega_1\omega_2}}Y_{\ell_1 m_1}^{*}(\Omega_1)Y_{\ell_2 m_2}(\Omega_1)f^{\mathrm{up} }_{\omega_1\ell_1 m_1}(x_{0,1})f^{\mathrm{up} *}_{\omega_2\ell_2 m_2}(x_{0,2})\notag
    \\
    &=
    \int d\Omega_{1}
    \int_{0}^{\infty}d\omega\,
    \int_0^\infty d\omega_{1}
    \int_0^{\infty}d\omega_{2}\frac{\delta(\omega_{1}-\omega)\delta(\omega_2-\omega)}{\sqrt{\omega_{1}\omega_{2}}}\notag
    \\
    & \quad\times\sum_{\ell_1,m_1}  \sum_{\ell_2,m_2} 
    \left(\frac{\omega e^{+\epsilon \omega}}{e^{\beta_H\omega}-1}Y_{\ell_1 m_1}(\Omega_1)Y_{\ell_2 m_2}^{*}(\Omega_1)f^{\mathrm{up} *}_{\omega_1\ell_1 m_1}(x_{0,1})f^{\mathrm{up} }_{\omega_2\ell_2 m_2}(x_{0,2})\right.\notag
    \\
    &\hspace{2cm}\left.+
    \frac{\omega e^{-\epsilon \omega}}{1-e^{-\beta_H\omega}}Y_{\ell_1 m_1}^{*}(\Omega_1)Y_{\ell_2 m_2}(\Omega_1)f^{\mathrm{up}}_{\omega_1\ell_1 m_1}(x_{0,1})f^{\mathrm{up} *}_{\omega_2\ell_2 m_2}(x_{0,2})\right)
\end{align}
The second equality was obtained by changing the variable as $\omega\to-\omega$ in the first term. Then, completing the $\omega_{1}$ and $\omega_{2}$ integrals, and $\Omega_1$ integral using the orthonormality of the spherical harmonics given by
\begin{align}
    \label{eq: Y completeness}
    \int d\Omega Y_{\ell_1 m_1}(\Omega)Y^{*}_{\ell_2 m_2}(\Omega)=\delta_{\ell_1 \ell_2}\delta_{m_1m_2},
\end{align}
and completing the sum over $\ell_{2}$ and $m_{2}$, we obtain 
\begin{align}
    \label{eq: W2 horizon appendix}
    W_{2,\mathcal{H}^+}(x_1,x_2)
    &=
    \sum_{\ell_1, m_1}\int_0^\infty d\omega
    \Bigg[
        \frac{e^{-\epsilon \omega}f^{\rm up}_{\omega\ell_1 m_1}(x_{0,1})
        f^{{\rm up}*}_{\omega\ell_1 m_1}(x_{0,2})}{1-e^{-\beta_H\omega}}\,
        +
        \frac{ e^{+\epsilon \omega}f^{{\rm up}*}_{\omega\ell_1 m_1}(x_{0,1})
        f^{\rm up}_{\omega\ell_1 m_1}(x_{0,2})}{e^{\beta_H\omega}-1}\,
    \Bigg] .
\end{align}
Furthermore, we can use Eq.~\eqref{eq: up mode function late time} to write the mode function as a function of the late time point $x_{j}$, instead of the reference point $x_{0,j}$. The factor $e^{i\omega T}$ cancels, so we have
\begin{align}
    \label{eq: ffx_0=ffX}
    f^{\rm up}_{\omega\ell_1 m_1}(x_{0,1})
        f^{{\rm up}*}_{\omega\ell_1 m_1}(x_{0,2})=f^{\rm up}_{\omega\ell_1 m_1}(x_{1})
        f^{{\rm up}*}_{\omega\ell_1 m_1}(x_{2}).
\end{align}
Plugging Eq.~\eqref{eq: ffx_0=ffX} into Eq.~\eqref{eq: W2 horizon appendix}, and suppressing the regulator $\epsilon$, we obtain Eq.~\eqref{eq: W horizon part}.

\subsection{Infinity part: Derivation of Eq.~\eqref{eq: W null infinity part}}\label{app: detailed calculations infinity}
The calculation follows similarly to the derivation of Eq.~\eqref{eq: W horizon part}. Plugging Eqs.~\eqref{eq: define Einfinity} and \eqref{eq: del del W infinity fourier} into Eq.~\eqref{eq: W from far}, we have
    \begin{align}
        W_{2,\rm far}(x_{1},x_{2})
    &=4\int_{c_{0}\sqrt{T}}^{\infty}dv_{1}  \int d\Omega_{1}
    \int_{c_{0}\sqrt{T}}^{\infty}dv_{2}  \int d\Omega_{2}\,
    \frac{\delta(\Omega_1,\Omega_2)}{4\pi}
    \int_0^\infty d\omega\,
    \omega\,e^{-i\omega(v_1-v_2-i\epsilon)}\notag
    \\
    &\times
    i\sum_{\ell_{1},m_{1}}\int_0^\infty d\omega_{1} \frac{1}{\sqrt{4\pi \omega_{1}}}\left(Y_{\ell_{1} m_{1}}(\Omega_{1})e^{-i\omega_1 v_{1}}f^{\mathrm{in} *}_{\omega_{1}\ell_{1} m_{1}}(x_{1})-Y_{\ell_{1} m_{1}}^*(\Omega_{1})e^{i\omega_{1} v_{1}}f^{\mathrm{in} }_{\omega_{1}\ell_{1} m_{1}}(x_{1})\right)\notag
    \\
    &\times
    i\sum_{\ell_{2},m_{2}}\int_0^\infty d\omega_{2} \frac{1}{\sqrt{4\pi \omega_{2}}}\left(Y_{\ell_{2} m_{2}}(\Omega_{2})e^{-i\omega_2 v_{2}}f^{\mathrm{in} *}_{\omega_{2}\ell_{2} m_{2}}(x_{2})-Y_{\ell_{2} m_{2}}^*(\Omega_{2})e^{i\omega_{2} v_{2}}f^{\mathrm{in} }_{\omega_{2}\ell_{2} m_{2}}(x_{2})\right)\notag
    \\
    &=
    -\frac{1}{4\pi^2}\int_{c_{0}\sqrt{T}-T}^{\infty}dw_{1}  \int d\Omega_{1}
    \int_{c_{0}\sqrt{T}-T}^{\infty}dw_{2}  \,
    \int_0^\infty d\omega\,
    \omega\,e^{-i\omega(w_1-w_2-i\epsilon)}\notag
    \\
    &\times
    \sum_{\ell_{1},m_{1}}\int_0^\infty d\omega_{1} \frac{1}{\sqrt{ \omega_{1}}}\left(Y_{\ell_{1} m_{1}}(\Omega_{1})e^{-i\omega_1 w_{1}}e^{-i\omega_{1}T}f^{\mathrm{in} *}_{\omega_{1}\ell_{1} m_{1}}(x_{1})-Y_{\ell_{1} m_{1}}^*(\Omega_{1})e^{i\omega_{1} w_{1}}e^{i\omega_{1} T}f^{\mathrm{in} }_{\omega_{1}\ell_{1} m_{1}}(x_{1})\right)\notag
    \\
    &\times
    \sum_{\ell_{2},m_{2}}\int_0^\infty d\omega_{2} \frac{1}{\sqrt{ \omega_{2}}}\left(Y_{\ell_{2} m_{2}}(\Omega_{1})e^{-i\omega_2 w_{2}}e^{-i\omega_2 T}f^{\mathrm{in} *}_{\omega_{2}\ell_{2} m_{2}}(x_{2})-Y_{\ell_{2} m_{2}}^*(\Omega_{1})e^{i\omega_{2} w_{2}}e^{i\omega_{2} T}f^{\mathrm{in} }_{\omega_{2}\ell_{2} m_{2}}(x_{2})\right)
    \end{align}
where we change the variable from $v_{j}$ to $w_{j}$ as $v_{j}=T+w_{j}$.
Then, similar to Eq.~\eqref{eq: up mode function late time}, we have
\begin{align}
    \label{eq: in mode function late time}
    e^{i\omega_j T}f^{\mathrm{in}}_{\omega_{j}\ell_{j} m_{j}}(x_{j})
    =f^{\mathrm{in}}_{\omega_{j}\ell_{j} m_{j}}(x_{0,j}). 
\end{align}
In the late time limit, the lower end of the $w_{j}$ integral becomes $c_{0}\sqrt{T}-T\to-\infty$. Then, we can compute the $w_{j}$ integral which produces the delta function as
\begin{align}
     W_{2,\rm far}(x_{1},x_{2})
    &=
    -  \int d\Omega_{1} \,
   \int_0^\infty \frac{d\omega_1}{\sqrt{\omega_{1}}}\int_0^\infty\frac{d\omega_2}{\sqrt{\omega_{2}}}\int_0^\infty d\omega\,
    \omega e^{-\epsilon \omega}\notag
    \\
    &\times
    \sum_{\ell_{1},m_{1}} \left(\delta(\omega_{1}+\omega)Y_{\ell_{1} m_{1}}(\Omega_{1})f^{\mathrm{in} *}_{\omega_{1}\ell_{1} m_{1}}(x_{0,1})-\delta(\omega_{1}-\omega)Y_{\ell_{1} m_{1}}^*(\Omega_{1})f^{\mathrm{in} }_{\omega_{1}\ell_{1} m_{1}}(x_{0,1})\right)\notag
    \\
    &\times
    \sum_{\ell_{2},m_{2}}\left(\delta(\omega_2-\omega)Y_{\ell_{2} m_{2}}(\Omega_{1})f^{\mathrm{in} *}_{\omega_{2}\ell_{2} m_{2}}(x_{0,2})-\delta(\omega_2+\omega)Y_{\ell_{2} m_{2}}^*(\Omega_{1})f^{\mathrm{in} }_{\omega_{2}\ell_{2} m_{2}}(x_{0,2})\right). 
\end{align}
Here, $\omega_1$, $\omega_2$, and $\omega$ are all positive. In this case, only the term containing $\delta(\omega_1-\omega)\delta(\omega_2-\omega)$ gives nonzero contribution. 
Keeping this in mind, we compute the $\omega_{1}$ and $\omega_2$ integrals, and the $\Omega_1$ integral using Eq.~\eqref{eq: Y completeness} followed by computing the sum over $\ell_{2}$ and $m_{2}$, we obtain
\begin{align}
    \label{eq: W2 infinity appendix}
     W_{2,\rm far}(x_{1},x_{2})
    &= \sum_{\ell_{1},m_{1}}\int_0^\infty d\omega\ e^{-\epsilon \omega}f^{\mathrm{in} }_{\omega\ell_{1} m_{1}}(x_{0,1})f^{\mathrm{in} *}_{\omega\ell_{1} m_{1}}(x_{0,2}).
\end{align}
Similar to Eq.~\eqref{eq: ffx_0=ffX}, we have the following relation using Eq.~\eqref{eq: in mode function late time},
\begin{align}
    \label{eq: ffx_0=ffX in}
    f^{\rm in}_{\omega\ell_1 m_1}(x_{0,1})
        f^{{\rm in}*}_{\omega\ell_1 m_1}(x_{0,2})=f^{\rm in}_{\omega\ell_1 m_1}(x_{1})
        f^{{\rm in}*}_{\omega\ell_1 m_1}(x_{2}).
\end{align}
Then, using Eq.~\eqref{eq: ffx_0=ffX in} in Eq.~\eqref{eq: W2 infinity appendix} (and suppressing $\epsilon$) gives Eq.~\eqref{eq: W null infinity part}.

\end{widetext}

\bibliography{UniquenessUnruh}
\bibliographystyle{utphys}
\end{document}